\documentclass[fleqn,usenatbib,useAMS]{mnras}

\usepackage{graphicx}	
\usepackage{amsmath}	
\usepackage{multicol}        
\usepackage{pdflscape}	
\usepackage{orcidlink}
\usepackage{mathtools}
\UseRawInputEncoding
\RequirePackage{fix-cm}

\usepackage[T1]{fontenc}
\usepackage{ae,aecompl}

\usepackage{newtxtext,newtxmath}

\title[Halo Tabulation Method on Multiple Tracers]{The Halo Tabulation Method on Multiple Galaxy Tracers}

\author[A. Menegas et al.]{%
  Alexander Menegas\orcidlink{0009-0005-9320-6634},$^{1}$\thanks{E-mail: alexander.n.menegas@durham.ac.uk}
  Carlos S. Frenk\orcidlink{0000-0002-2338-716X},$^{1}$
  Adrian Jenkins\orcidlink{0000-0003-4389-2232},$^{1}$
  Willem Elbers\orcidlink{0000-0002-2207-6108}$^{1}$
  \\
  $^{1}$Institute for Computational Cosmology, Durham University, South Road, Durham DH1 3LE, UK
}

\date{Last updated 22 December 2026; in original form 22 December 2026}

\pubyear{{\the\year{}}}

\begin{document}
\label{firstpage}
\pagerange{\pageref{firstpage}--\pageref{lastpage}}
\maketitle

\begin{abstract}
The halo tabulation method is an efficient means of repeatedly calculating the two-point correlation function of a mock galaxy catalogue made from the Halo Occupation Distribution (HOD) model. This allows for fast fitting of HOD parameters to observational data. In this work, we extend the halo tabulation method to mock galaxy catalogues with multiple tracers, allowing it to fit mock galaxy catalogues with Luminous Red Galaxies (LRGs), Emission Line Galaxies (ELGs), and Quasi-Stellar Objects (QSOs) to data. In particular, we explain how to incorporate the following extensions into the halo tabulation method: cross-correlations between two tracers with different radial distributions around halos, correlation between the number of ELG satellites and the type of the central galaxy in a halo (``ELG conformity''), and a constant dependence on parameters other than halo mass, such as environmental overdensity (``secondary bias''). We use this to create multi-tracer mocks with HOD parameters fit to Data Release 1 of the Dark Energy Spectroscopic Instrument (DESI) Survey, and analyse the resulting fits. We find that ELG conformity and secondary bias aid in improving the fit of the mocks' clustering to observational data, though the reduced $\chi^2$ is still greater than when ELGs are excluded from the mocks.
\end{abstract}




\section{Introduction}\label{sec:intro}
\subsection{The DESI survey}\label{sec:desi_intro}

The Dark Energy Spectroscopic Instrument (DESI) survey \citep{desicollaboration2016desiexperimentisciencetargeting} is an ongoing spectroscopic galaxy survey designed to identify the redshifts of more than fifty million galaxies and quasars, and in doing so measure the large-scale structure of the Universe. Such large-scale structure may be used to constrain a variety of cosmological parameters and models, such as the accelerated expansion of the Universe and the sum of the neutrino masses, via measuring effects such as baryon acoustic oscillations \citep{desi_dr1_bao} and redshift-space distortions \citep{desi_dr1_fullshape_key_paper}. DESI currently uses four different types of galaxies as ``tracers'' of the large-scale structure: the Bright Galaxy Survey (BGS), Luminous Red Galaxies (LRGs), Emission Line Galaxies (ELGs), and Quasi-Stellar Objects (QSOs).

The Bright Galaxy Survey is the set of DESI galaxies at redshift less than 0.4. These may be treated independently in analyses because they are observed separately: they are the only extragalactic targets observed by DESI during `bright time' conditions, with a relatively bright sky. As such, there is less concern of cross-tracer systematics, such as fiber collisions between different tracers, affecting the BGS analysis.

On the other hand, the other three tracers are not so easily separable. All three of LRGs, ELGs, and QSOs can be found between $z=0.8$ and $z=1.1$, and all three are observed during `dark time' conditions, allowing for systematic effects in observations of one tracer to impact the others. For both these reasons, it is desirable to be able to consider all three tracers at once: both for the purpose of getting better estimates on cosmological parameters, as their cross-correlations contain valuable cosmological information already exploited in several recent analyses \citep[e.g.][]{RosadoMarin26,Valcin26}, and for properly treating systematic effects.

\subsection{Mock galaxy catalogues}\label{sec:mocks_intro}
Mock galaxy catalogues (hereafter also referred to as ``mocks'' for brevity) are a collection of galaxies produced from a cosmological simulation. These are typically designed to mimic observations to varying levels of sophistication, and may do so in manners such as replicating survey geometry, incorporating observational effects, or incorporating redshift evolution.

Mock galaxy catalogues are an integral part of modern galaxy surveys. They are used in the creation of covariance matrices \citep[e.g.][]{Kitaura16,ezmock_desi_2024_validation}, which are in turn used for parameter estimation. They are also used to test systematic effects, as well as new statistical methods and parameters, such as the effective neutrino mass as seen in \cite{desi_dr2_neutrino}. As cosmologists are only able to study the one universe, mock catalogues are frequently the closest analogue to repeated experimental trials as seen in the other sciences.

For the same reasons that it may be desirable to consider LRGs, ELGs, and QSOs simultaneously in DESI analyses, it is also desirable to create mock galaxy catalogues which reproduce the clustering of all three of these tracers simultaneously. This includes reproducing the cross-correlation, as said cross-correlation is of statistical interest. While several works have considered mocks fit to cross-correlations between multiple DESI tracers, these have, to our knowledge, so far been limited to LRGs and ELGs in the DESI One-Percent Survey \citep{Gao23,yuan2023unravelingemissionlinegalaxy} and Data Release 1 \citep{Favole26}.

We have investigated the creation of such multi-tracer mock galaxy catalogues for LRGs, ELGs, and QSOs, and how their clustering may be fit to observational data when using the Halo Occupation Distribution method, or HOD, to assign galaxies to dark matter halos (see e.g. \citealt{peacock_smith_hod_introduction}). In particular, we have taken the associated halo tabulation method \citep{Zheng_Guo_2016} which is used to fit HOD-based mocks to observational data, and extended it to allow it to fit to cross-correlations between different tracers and incorporate various extensions to the HOD model. Using these methods, we have produced multi-tracer mocks fit to DESI Data Release 1 (DR1) \citep{DESI_DR1} from the FLAMINGO simulations \citep{FLAMINGO_intro,FLAMINGO_calibration_23,FLAMINGO_data_release_26}. FLAMINGO is a large suite of cosmological hydrodynamical simulations run using the \texttt{SWIFT} code \citep{SWIFT_intro}, aimed at large-scale structure and galaxy cluster studies. In this work, we rely on the gravity-only counterparts of these simulations. This nevertheless opens up the possibility, in future work, of cross-correlating mock DESI galaxies with observables constructed from the hydrodynamical simulations, such as CMB secondary anisotropies \citep{Yang26}.

In section \ref{sec:multi-tracer_mocks}, we introduce our HOD model and the extensions we incorporate in the creation of mocks with multiple tracers: secondary biases (explained in section \ref{sec:introducing_2ndb}) and ELG conformity (explained in section \ref{sec:conformity}). Section \ref{sec:tabulationmethod} discusses the halo tabulation method, and explains how the halo tabulation method may be extended to the case of multiple tracers, while incorporating the aforementioned extensions to the HOD model. Section \ref{section:analysis} discusses the multi-tracer mock galaxy catalogues themselves: section \ref{sec:mock_methods} goes over the specifics of how our mocks were created, and section \ref{sec:results} analyses the mocks, with a particular focus on analysing the fits to observational data.

Finally, section \ref{section:conclusions} contains our conclusions.

\section{Multi-tracer mocks}\label{sec:multi-tracer_mocks}
\subsection{Baseline HOD model}\label{sec:hod_baseline_model}
The HOD model rests upon the ``HOD assumption'': the expected number of central and satellite galaxies of each type in a dark matter halo is a function solely of the halo's physical properties. This is a particularly phenomenological model of the galaxy-halo connection which pays no heed to the underlying physics; its advantage is that it is simple to apply to the output of a simulation, and it can be fit to observations using a relatively small number of free parameters. Another advantage is that fitting said parameters to observational data can be performed particularly efficiently using the ``halo tabulation method'', which will be discussed in detail in Section \ref{sec:tabulationmethod}. In this work, as in similar investigations, the primary physical property of our concern is the halo's mass, and in absence of further elaboration, ``HOD function'' will be used to reference the expected number of central or satellite galaxies in a halo as a function of that halo's mass (which we interpret as the total mass enclosed in a sphere surrounding the halo's centre whose density is 200 times the critical density of the Universe). Typically, one function is used for the probability that the halo hosts a central galaxy, and one is used for the expected number of satellite galaxies.

Extending the HOD model to multiple types of galaxies has been performed using the ``Multi-Tracer HOD'' model, or MTHOD \citep{MTHOD}. Doing so requires using separate HOD functions for each tracer. If one is not concerned with fitting to observational data, these may almost be treated independently; the one exception is that the halo is limited to a single central galaxy. That is, the summed probabilities of the central HOD functions across all tracers may never exceed 1 for any halo mass. This may be done by including a parameter $p_\textup{max}$ in the central HOD function of all three tracers, which takes values between 0 and 1 and represents the peak completeness in the central tracer occupation. For example, in the case of LRGs and QSOs (both of which adopt an error-function central HOD, as seen in e.g. \citealt{Zheng_LRG_HOD_2005}), $p_\textup{max}$ represents the probability that a high-mass halo will host a central LRG or QSO respectively. The central galaxy type is then given by a categorical distribution, where the probability of each tracer type is given by the value of that tracer's central HOD at the mass of the halo in question. In the case that the central HODs sum to less than 1, ``no central galaxy'' is considered a valid outcome. The number of satellite galaxies of each tracer type is given by a Poisson distribution with mean equal to the relevant satellite HOD function at the halo's mass. For each tracer, this is independent of the number of satellites of other tracer types. In the baseline model, it is also independent of the type (or even existence) of a central galaxy; this assumption will be broken when we introduce ELG conformity, as outlined in section \ref{sec:conformity}.

The fact that satellite galaxies in the mock are free to inhabit halos without a central tracer may seem unphysical. Likewise, the fact that the total probability for a halo's central occupation is allowed to be less than one may appear to go against models of the halo occupation fraction such as \cite{Benitez_Llambay_2020_halooccupationfraction}, in which all halos above a mass of $5\times10^9\mathrm{M}_\odot$ are expected to possess galaxies. The intended physical interpretation of our model is that, while all halos in the sample possess some sort of galaxy, only some of these are considered tracers for a survey such as DESI. Each halo which is not given a central galaxy in the mock catalogue is considered to still have a central galaxy, just one which is too faint to be an LRG, not star-forming like an ELG, and without an active nucleus like a QSO. In the following, any reference to ``nonexistence of a central galaxy'' in a halo simply refers to any halo which does not have a central LRG, ELG, or QSO.

For the baseline HOD functions, we broadly follow \cite{Yuan2021_AbacusHOD}, which takes the form of its LRG and QSO HOD functions from \cite{Zheng_LRG_HOD_2007}, and the ELG HOD function from \cite{MTHOD}. Note that different tracers use different parameters; for example, the $M_\textup{cut}$ used in the LRG central HOD is different from the $M_\textup{cut}$ used in the QSO central HOD (but it is not different from that used in the LRG satellite HOD).
\begin{align}
    n_\textup{cen}^\textup{LRG}(M) &= \frac{1}{2}\textup{erfc}\left[\frac{\log_{10}(M_\textup{cut}/M)}{\sqrt{2}\sigma}\right] \label{eq:n_cen_lrg},\\
    n_\textup{sat}^\textup{LRG}(M) &= \left[\frac{M-\kappa M_\textup{cut}}{M_1}\right]^\alpha n_\textup{cen}^\textup{LRG}(M) \label{eq:n_sat_lrg},\\
    n_\textup{cen}^\textup{ELG}(M) &= 2p_\textup{max}\phi(M)\Phi(\gamma M) \label{eq:n_cen_elg},\\
    \phi(x) &= \mathcal{N}(\log_{10}M_\textup{cut},\sigma),\\
    \Phi(x) &= \int_{-\infty}^x\phi(t)dt = \frac{1}{2}\left[1+\textup{erf}\left(\frac{x}{\sqrt{2}}\right)\right],\\
    n_\textup{sat}^\textup{ELG}(M) &= \left[\frac{M-\kappa M_\textup{cut}}{M_1}\right]^\alpha,\\
    n_\textup{cen}^\textup{QSO}(M) &= \frac{1}{2}p_\textup{max}\textup{erfc}\left[\frac{\log_{10}(M_\textup{cut}/M)}{\sqrt{2}\sigma}\right],\\
    n_\textup{sat}^\textup{QSO}(M) &= \left[\frac{M-\kappa M_\textup{cut}}{M_1}\right]^\alpha, \label{eq:n_sat_qso}
\end{align}
where the $\mathcal{N}$ used in the ELG central HOD is the normal distribution. The full list of parameters in the baseline multi-tracer HOD model is: $M_\textup{cut}, M_1, \sigma, \alpha,$ and $\kappa$ for LRGs; $p_\textup{max}, M_\textup{cut}, M_1, \gamma, \sigma, \alpha,$ and $\kappa$ for ELGs; and $p_\textup{max}, M_\textup{cut}, M_1, \sigma, \alpha,$ and $\kappa$ for QSOs.

The lack of a $p_\textup{max}$ parameter in the central HOD for LRGs is because such a parameter is degenerate with our treatment of survey incompleteness: for a given tracer, we incorporate the effect of an incompleteness factor (between 0 and 1) by removing a uniform random sample of that tracer from the final mock, independently of spatial distribution and properties such as whether the galaxy is a central or satellite. A different incompleteness factor is allowed for the three tracers. (Our implementation very slightly differs from the implementation of incompleteness in \cite{Yuan2021_AbacusHOD}, in which the incompleteness factor provides a flat multiplier on $n_\textup{cen}$ and $n_\textup{sat}$ for a given tracer; removing galaxies from the complete mock rather than reducing the chance they are added to the mock results in an easier implementation of ELG conformity, which is assumed to be independent of survey incompleteness.)

Our treatment of central ELGs differs from previous studies in that it does not incorporate a $Q$ parameter as shown in Equations 3-6 of \cite{Yuan2021_AbacusHOD}, which represents the quenching efficiency for high mass halos. In preliminary testing of fitting the HOD parameters to observational data, it was found that the data prefers high (>20) values of $Q$ which are poorly constrained. In particular, setting $Q$ to infinity (which represents a complete lack of ELGs as the central galaxies of high-mass halos) results in a negligible loss to the goodness-of-fit. Therefore, we do not incorporate it in the rest of our analysis.

The above specifies (the distribution of) how many galaxies of a certain tracer type are placed in a given halo. The positions of central galaxies are placed at the centre of the halo (given by the halo's centre of mass) and are given the same velocity as the halo (the velocity of the halo's centre of mass). Satellite galaxies are placed around the centre of the halo, using a spherically-symmetric distribution. In the case of LRGs and QSOs, this profile is chosen to be an NFW profile \citep{NFW}, where the scale radius is such that the average density within that radius is 200 times the critical density of the Universe, and the concentration parameter is defined to be the ratios of the radii which enclose 98\% and 25\% of the halo's mass, following the methods of \cite{Yuan2021_AbacusHOD}. ELGs, however, are expected to preferentially occupy the outskirts of halos \citep{alvaro_raul_2018}; following the recommendation of \cite{rocher2024desionepercentsurveyexploring}, we assign a fraction of ELGs $f_\textup{exp}$ to an exponential radial distribution,
\begin{align*}
    \frac{dN(r)}{dr} = e^{-r/(\tau\cdot r_s)},
\end{align*}
where $\tau$ is a constant and $r_s$ is the scale radius of the halo. The remaining ELGs are given an NFW profile as above, but where the scale radius has been scaled by a factor $\lambda_\textup{NFW}$. We take the values of $f_\textup{exp}, \tau,$ and $\lambda_\textup{NFW}$ from Table 6 of \cite{rocher2024desionepercentsurveyexploring}. Satellite velocities are chosen from a normal distribution along each dimension, with mean equal to the halo's velocity along that direction and standard deviation equal to the halo's velocity dispersion divided by $\sqrt{3}$ (such that the 3d velocity dispersion of the satellites equals that of the halo).

\subsection{Secondary biases}\label{sec:introducing_2ndb}
The mass-based HOD model, in which the expected number of galaxies depends solely on a halo's mass, is not perfect. Arguably its major weakness is that it ignores assembly bias: in simulations, two halos with the same mass but with a different halo assembly history may have substantially different expected numbers of galaxies, and therefore different galaxy clustering, a phenomenon known as assembly bias (see e.g. \cite{Gao_assemblybias}).

Following \cite{Yuan2021_2ndb}, we account for assembly bias and related effects (hereafter ``secondary biases'') via mixing them with the halo mass, such that the ``effective mass'' of a halo is a combination of its actual mass (for which we use the $M_{200,\textup{c}}$ --- the mass within a sphere which encloses a region of space with density 200 times the critical density of the Universe), its concentration, and its local overdensity. The latter is defined as follows: A halo's neighborhood as the region outside the radius at which 98\% of the halo's mass is enclosed, but within 5~Mpc~$h^{-1}$; then, a halo's local overdensity is defined as the total mass of all halos within the neighborhood, divided by the average enclosed mass within the neighborhood.

The essence of our treatment of the secondary bias comes from \cite{Yuan2021_AbacusHOD}'s implementation in AbacusHOD of \cite{Xu_2021_AB_perscription}'s prescription. In this, each halo is given two values $c^\textup{rank}$ and $\delta^\textup{rank}$, their ``rank'' in concentration and local overdensity respectively, normalised uniformly from 0 to 1; so, for example, a halo with the median concentration would have $c^\textup{rank} = 0.5$. These are then mixed linearly with the halo mass to modify the (otherwise fixed) HOD parameters on a per-halo basis:
\begin{align}\label{eq:2ndb_terms}
    \log_{10}M^\textup{mod,cen}_\textup{cut} =& \log_{10}M_\textup{cut} \\
    &+ A_\textup{cen}(c^\textup{rank}-0.5)+B_\textup{cen}(\delta^\textup{rank}-0.5),\nonumber\\
    \log_{10}M^\textup{mod,sat}_\textup{cut} =& \log_{10}M_\textup{cut} \\
    &+ A_\textup{sat}(c^\textup{rank}-0.5)+B_\textup{sat}(\delta^\textup{rank}-0.5),\nonumber\\
    \log_{10}M^\textup{mod}_\textup{1} =& \log_{10}M_\textup{1} \\
    &+ A_\textup{sat}(c^\textup{rank}-0.5)+B_\textup{sat}(\delta^\textup{rank}-0.5).\nonumber
\end{align}
Here, for each halo, $\log_{10}M^\textup{mod,cen}_\textup{cut}$ substitutes for $\log_{10}M_\textup{cut}$ in the central HOD, while $\log_{10}M^\textup{mod,sat}_\textup{cut}$ and $\log_{10}M^\textup{mod}_\textup{1}$ substitute for the respective parameters in the satellite HOD. $A_\textup{cen},\ B_\textup{cen},\ A_\textup{sat},$ and $B_\textup{sat}$ are four parameters which control the magnitude and sign of the effects of concentration and local overdensity on the HODs. These are fit to observational data (though doing so is not done in the same manner as for the other HOD parameters due to technical reasons; see section \ref{sec:tabulation_2ndb}). In principle, a separate set of bias parameters may be fit and used for every tracer; in practice, for similar technical reasons, we use the same set of bias parameters for LRGs and QSOs.

The main difference between our implementation and the aforementioned AbacusHOD implementation is that in the latter, exactly one $\log M_\textup{cut}^\textup{mod}$ is used, and is determined by the central bias parameters $A_\textup{cen},\ B_\textup{cen}$. On the other hand, in our implementation, two different values of $\log M_\textup{cut}^\textup{mod}$ are used: one modified by the central bias parameters, and one by the satellite bias parameters. The central bias parameters are only used when calculating the expected number of central galaxies, and vice versa for the satellite parameters. This is done for technical reasons related to the tabulation method's treatment of central and satellite terms, which will be expanded upon in section \ref{sec:tabulation_2ndb}.

\subsection{ELG conformity}\label{sec:conformity}
Galactic conformity, as introduced in \cite{conformity_intro}, is a phenomenon where galaxies which are correlated in space are also correlated in their properties. Being star-forming is one such property, as was discovered in the DESI One-Percent Data \citep{desi_onepercent}; investigations of the DESI One-Percent Survey ELG sample \citep{rocher2024desionepercentsurveyexploring} reveal that ELGs have greater correlation on one-halo scales (specifically, below 0.2~Mpc/$h$ in $r_p$) than can be explained using the traditional HOD model above, wherein the expected number of satellite ELGs is a power law independent on the properties (or even existence) of the halo's central galaxy. The solution found was to incorporate conformity, specifically in the sense that ELG satellites are more likely to be found around ELG central galaxies than around other types of centrals.

High clustering of ELGs on small scales can also be produced by having a very low $\alpha$ parameter for ELG satellites, corresponding to a satellite HOD function with a very small slope. This places a higher number of ELGs in low-mass halos, which naturally places them closer together. However, the resulting low value of $\alpha$ is considered physically implausible by \cite{rocher2024desionepercentsurveyexploring}. \cite{yuan2023unravelingemissionlinegalaxy} find that the degeneracy can be broken with a model in which star formation is triggered by galaxy mergers. This can be applied to ELGs in the HOD model via having multiple different versions of the $\log M_1$ parameter, depending upon the type of central galaxy in the halo. (The other tracers only have one $\log M_1$ parameter, as in the baseline multi-tracer HOD model.) In particular, it was discovered that using one extra ELG satellite parameter $\log M_{1,\textup{EE}}$ if the halo hosted a central ELG, and the standard $\log M_1$ otherwise, yields a substantial decrease to the $\chi^2/$D.O.F. value when fitting ELG and LRG HOD parameters to the ELG and LRG autocorrelations as well as the LRGxELG cross-correlation. It was also investigated whether using different $\log M_1$ parameters for halos which contain a central LRG vs. those which contain no central galaxy was beneficial, but this was found to not provide a significant improvement to the goodness-of-fit.

In this work, we implement and investigate this version of ELG conformity. We investigate the variation with two variants of the ELG $\log M_1$ parameter: one for the case of an ELG central galaxy, and the other for a non-ELG central (which may be an LRG, QSO, or the lack of a central tracer entirely). Both of these variants are modified on a per-halo basis by the same assembly bias parameters (see section \ref{sec:introducing_2ndb}).
\section{The halo tabulation method}\label{sec:tabulationmethod}
The halo tabulation method, which we use in order to calculate the projected correlation function efficiently, was introduced by \cite{Zheng_Guo_2016}. We use an implementation derived from that of \cite{Grove_2023} and \cite{Smith_2024}, originally used for creating mocks for the Bright Galaxy Survey.

In this section, we discuss the base algorithm for the halo tabulation method as implemented by the aforementioned works, which is designed for calculating the autocorrelation of a HOD-based mock galaxy catalogue. We also present our extension to this implementation for cross-correlation between two families of tracers and for ELG conformity as discussed in section \ref{sec:conformity}, as well as how we incorporate secondary biases into the calculations.

\subsection{Base algorithm for the halo tabulation method}
Calculating the galaxy two-point correlation function entails, among other steps, binning the distances between pairs of galaxies in the sample. This procedure is slow, scaling quadratically with the number of galaxies, and is typically the bottleneck when calculating the correlation function on a large dataset. Dedicated algorithms for calculating the correlation function improve the speed, such as \texttt{Corrfunc} \citep{Sinha_2019}, which was used to fit the HOD parameters of the \texttt{AbacusSummit} simulations as seen in \cite{Yuan2021_AbacusHOD}. However, these are still insufficient for performing a full posterior sampling of the HOD parameter space of multiple tracers simultaneously, which may have upwards of 20 dimensions depending upon HOD models.

The tabulation method, rather than binning the distances between pairs of galaxies, instead performs the binning on pairs of halos. In brief, the expected number of galaxies separated by a given distance can then be calculated based upon the number of halos separated by that distance, and the expected number of galaxies within those halos. The motivation for the tabulation method is that it is able to calculate the correlation function many times for different values of the HOD parameters efficiently: while it has a large upfront cost --- typically larger than that of calculating the galaxy two-point correlation function via the ``standard'' method, due to the large number of halos --- this tabulation need only be performed once for each simulation, after which the correlation function may be calculated many times very quickly. This makes it ideal for fitting HOD parameters to observational data, which requires sampling the parameter space at many points, especially if a full posterior analysis of the parameter space is desired.

The essence of the tabulation method is as follows, as shown in \cite{Zheng_Guo_2016}. The two-point correlation function, $\xi(\mathbf{r})$, can be estimated by the following expression, as discussed by \cite{Landy_Szalay}:
\begin{align}
\xi(\mathbf{r}) &= \frac{GG(\mathbf{r})}{RR(\mathbf{r})} - 1.
\end{align}
Here, $\mathbf{r}$ represents a specific displacement, and may be in real space or redshift space. In real space, assuming an isotropic universe, $\xi$ only depends on the magnitude of $\mathbf{r}$; in redshift space, $\mathbf{r}$ may instead be decomposed into $r_p$ and $\pi$, the distances in the transverse and line-of-sight direction respectively. $GG(\mathbf{r})$ is the number of pairs of galaxies with separation $\mathbf{r}$, and $RR(\mathbf{r})$ is the number of pairs of randomly-distributed galaxies with the same number density. In a periodic cubic box, the latter may be calculated analytically (see Equation \ref{RR_analytic} below).

$GG$ may be split into one-halo and two-halo terms, representing pairs of galaxies in the same halo and in two different halos respectively:
\begin{align}
GG(\mathbf{r}) =&\ GG^{1h}(\mathbf{r}) + GG^{2h}(\mathbf{r}).
\end{align}
Using the HOD assumption that the likelihood of a central or satellite galaxy appearing in a halo depends only upon that halo's mass $M$, the first term (the one-halo term) may be further decomposed as follows:
\begin{align}
GG^{1h}(\mathbf{r}) = \int dM\ n(M)\left\langle N_\textup{pair}(M) \right\rangle f^{1h}(\mathbf{r};M),
\end{align}
where $n_M$ is the number of halos of mass $M$, $\left\langle N_\textup{pair}(M) \right\rangle$ is the expected number of pairs of galaxies within a halo of mass $M$, and $f^{1h}(\mathbf{r};M)$ is the probability distribution of two galaxies within a halo of mass $M$ being separated by displacement $\mathbf{r}$. Of note is that the only term which relies upon the HOD parameters is $\left\langle N_\textup{pair}(M) \right\rangle$, which is relatively quick to calculate (as we will see below), while the term corresponding to the expensive pair distance binning is $f^{1h}(\mathbf{r};M)$, which does not depend upon the HOD parameters and may therefore be precomputed. The two-halo term is similar:
\begin{align}
&GG^{2h}(\mathbf{r}) = \\
&\iint dM_1dM_2\ n(M_1)n(M_2)\left\langle N_\textup{pair}(M_1, M_2) \right\rangle f^{2h}(\mathbf{r};M_1,M_2)\nonumber.
\end{align}
Here, $\left\langle N_\textup{pair}(M_1,M_2) \right\rangle$ is now the expected number of inter-halo pairs of galaxies where one halo has mass $M_1$ and the other has mass $M_2$, and $f^{2h}(\mathbf{r};M_1,M_2)$ is the probability distribution of two galaxies in two separate halos of the given masses being separated by distance $\mathbf{r}$. The factor of 2 is to avoid double-counting.

Because the expected number of galaxies in a halo is dependent upon whether one is considering central or satellite galaxies, we likewise break down each of the above terms into separate terms on this same basis. The one-halo term is split into central-satellite pairs, i.e. ``censat'', and satellite-satellite pairs, i.e. ``satsat'':
\begin{align}
&GG^{1h}(\mathbf{r}) =&\\
& \int dM\ n(M)\left\langle N_\textup{cen}(M)N_\textup{sat}(M) \right\rangle f^{1h}_\textup{cs}(\mathbf{r};M)\nonumber\\
&+\int dM\ n(M)\left\langle \frac{N_\textup{sat}(M)\left[N_\textup{sat}(M)-1\right]}{2} \right\rangle f^{1h}_\textup{ss}(\mathbf{r};M)\nonumber,
\end{align}
And the two-halo term into central-central pairs (``cencen'') as well as censat and satsat:
\begin{align}
&GG^{2h}(\mathbf{r}) =\\
&\iint \frac{dM_1dM_2}{2}\ n(M_1)n(M_2)\left\langle N_\textup{cen}(M_1)N_\textup{cen}(M_2) \right\rangle f^{2h}_\textup{cc}(\mathbf{r};M_1,M_2)\nonumber\\
&+\iint dM_1dM_2\ n(M_1)n(M_2)\left\langle N_\textup{cen}(M_1)N_\textup{sat}(M_2) \right\rangle f^{2h}_\textup{cs}(\mathbf{r};M_1,M_2)\nonumber\\
&+\iint \frac{dM_1dM_2}{2}\ n(M_1)n(M_2)\left\langle N_\textup{sat}(M_1)N_\textup{sat}(M_2) \right\rangle f^{2h}_\textup{ss}(\mathbf{r};M_1,M_2).\nonumber
\end{align}
Note the factors of 2 which account for double-counting. Here, $N_\textup{cen}(M)$ and $N_\textup{sat}(M)$ are respectively the number of central and satellite galaxies in a halo of mass $M$; the expected values thereof are, by definition, the values of the central and satellite HOD functions at the given masses. The $f^{1h}$ and $f^{2h}$ distributions are also split into cencen (cc), censat (cs), and satsat (ss) terms as appropriate.

The \cite{Grove_2023} implementation of this method proceeds as follows. The integrals become a binning of halos into a finite number of logarithmically-spaced mass bins (a step which is also given in \cite{Zheng_Guo_2016}). In all, the decomposition becomes as follows:
\begin{align}
GG(\mathbf{r}) =& \sum_{i,j} \left\langle N_\textup{cen}(M_i)N_\textup{cen}(M_j) \right\rangle W_{ij}^\textup{cc}(\mathbf{r})\\
&+ \frac{1}{T}\sum_{i,j} \left\langle N_\textup{cen}(M_i)N_\textup{sat}(M_j) \right\rangle W_{ij}^\textup{cs}(\mathbf{r})\nonumber\\
&+ \frac{1}{T^2}\sum_{i,j} \left\langle N_\textup{sat}(M_i)N_\textup{sat}(M_j) \right\rangle W_{ij}^\textup{ss2}(\mathbf{r})\nonumber\\
&+ \frac{2}{T(T-1)}\sum_{i=j} \left\langle \frac{N_\textup{sat}(M_i)\left[N_\textup{sat}(M_j)-1\right]}{2} \right\rangle W_{ij}^\textup{ss1}(\mathbf{r})\nonumber.
\end{align}
The halo mass function $n$, the distance distributions $f$, and the double-counting factors of 2 have been combined into terms representing the total number of pairs of galaxies binned by separation and halo mass, written $W_{ij}^X(\mathbf{r})$, where $i$ and $j$ are indices which run over the list of halo masses. $X$ (a label, not a power) may be cc, cs, ss1, and ss2 for the cencen, censat, satsat 1-halo, and satsat 2-halo terms respectively. It is these terms which are precomputed before fitting. The 1-halo and 2-halo censat terms are combined into one, as they may be calculated together easily (see below). In practice, $W$ takes the form of a multi-dimensional array with dimension two plus the number of dimensions used for $\mathbf{r}$. For the redshift-space $r_p,\pi$ decomposition, $W$ is a four-dimensional array, where the $i,j,k,l$-th entry of (e.g.) the cencen term represents the number of pairs of halos where the first halo's mass is in bin $i$, the second's is in bin $j$, and the halos' centres are separated by transverse separation bin $k$ and line-of-sight bin $l$. From this point, we assume this $r_p,\pi$ decomposition of separation, though note that in principle any desired decomposition can be used.

The terms which are not cencen are not as straightforward. In particular, they include the value $T$. This comes from how we calculate $W^\textup{cs}$, $W^\textup{ss2}$, and $W^\textup{ss1}$. Within each halo, we assign exactly $T$ ``satellite position'' points to represent the positions of satellite galaxies, using the same spatial distribution with which we would assign actual galaxies in a mock (see section \ref{sec:hod_baseline_model}). (The satellite position points are called ``satellite tracers'' in \cite{Grove_2023} and \cite{Smith_2024}; we use different terminology here to avoid ambiguity with the three types of galaxy tracers.) The censat term $W_{ij}^\textup{cs}(r_p,\pi)$ represents the distances between the set of points occurring at the centres of halos, and the set of satellite position points, binned in both halos' mass, $r_p$, and $\pi$. Note that this value is proportional to $T$; we divide by $T$ to retrieve the value which corresponds to the number of such halos times the separation distribution. In practice, this censat term does not require a value of $T$ greater than 1.

The satsat terms are similar. When $T=1$, each pair of satellite positions corresponds to a unique two-halo pair, so $W_{ij}^\textup{ss2}$ may be calculated by binning the distances among the set of satellite positions. (When $T \neq 1$, some pairs correspond to intra-halo pairs; this makes it difficult to separate out the 1-halo part, so $T=1$ is recommended for this term.) On the other hand, for the 1-halo term, the number of pairs of satellite positions within each halo is $\frac{T(T-1)}{2}$, and so clearly $T=1$ does not suffice. Calculating $W_{ij}^\textup{ss1}$ involves binning the distances between $T$ satellite positions in each halo and then stacking the results across all halos. This is linear in the number of halos, as opposed to the other $W$ terms which are quadratic, so having a higher value of $T$ does not substantially impact the total cost of the tabulation; \cite{Smith_2024} found that $T=3$ is appropriate for this term, and so we use that value as well. Note also that $W_{ij}^\textup{ss1}$ is necessarily diagonal in $i$ and $j$, as each halo is of course in the same mass bin as itself.

To calculate $\left\langle N(M_i) N(M_j) \right\rangle$ for all but the satsat 1-halo term, we make use of the fact that the expected value of the product of two independent distributions is the product of their expected values, i.e. the product of the value of the appropriate HOD at the given masses. This does not apply to the satsat 1-halo term, where the expected number of pairs is instead $\left\langle\frac{N_\textup{sat}(N_\textup{sat}-1)}{2}\right\rangle$. For Poisson-distributed $N_\textup{sat}$, this equals $\frac{\left\langle N_\textup{sat}\right\rangle^2}{2}$. Using these, we may write out our final expression for $GG$ (where we write the expected number of central or satellite galaxies, the HOD value, as simply $N$ rather than $\langle N\rangle$ for brevity, and we also choose $T=1$ for censat and 2-halo satsat, and $T=3$ for 1-halo satsat):
\begin{align}
GG(r_p,\pi) =& \sum_{i,j} N_\textup{cen}(M_i)N_\textup{cen}(M_j) W_{ij}^\textup{cc}(r_p,\pi)\\
&+ \sum_{i,j}  N_\textup{cen}(M_i)N_\textup{sat}(M_j)  W_{ij}^\textup{cs}(r_p,\pi)\nonumber\\
&+ \sum_{i,j}  N_\textup{sat}(M_i)N_\textup{sat}(M_j)  W_{ij}^\textup{ss2}(r_p,\pi)\nonumber\\
&+ \frac{1}{6}\sum_{i=j} N_\textup{sat}(M_i)N_\textup{sat}(M_j)  W_{ij}^\textup{ss1}(r_p,\pi).\nonumber
\end{align}
The $RR$ term is much simpler. In a cubic box, the number of pairs of randomly-distributed galaxies is as follows:
\begin{align}\label{RR_analytic}
RR(r_p,\pi) dr_pd\pi = \frac{dV_c(r_p,\pi)}{V_\textup{box}}\frac{N(N-1)}{2},
\end{align}
where $V_c$ is the volume of the cylinder with radius $r_p$ and height $\pi$. $dV_c$ is the differential thickness when its dimensions are changed by an amount $dr_p$ and $d\pi$: this is equal to the area of an annulus of radius $r_p$ and thickness $dr_p$, multiplied by $d\pi$. Note that this is independent of $\pi$. $V_\textup{box}$ is the volume of the simulation box, and here $N$ is the total number of galaxies in the simulation. This depends on the HOD parameters; it can be evaluated by multiplying the HODs by the halo mass function and integrating (in practice, summing) over mass. As before, other decompositions of $\mathbf{r}$ may be used, in which case shapes other than a cylinder are to be used in place of $V_c$.

To find the projected correlation function $w_p(r_p)$, we simply integrate $\xi(r_p,\pi)$ over the line of sight:
\begin{align}
w_p(r_p) = 2\int_0^{\pi_\textup{max}}d\pi\ \xi(r_p,\pi).
\end{align}

\subsection{Cross-correlation calculation}
The above algorithm works for the autocorrelation of all tracer types with the standard HOD model. Calculating the cross-correlation is only slightly more complex, and only so when the spatial distribution between the two tracers is different. The estimator for cross-correlation is $\xi(r) = \frac{GG(r)}{GR(r)}-1$ rather than $\xi(r) = \frac{GG(r)}{RR(r)}-1$, where $GR(r)$ is the number of pairs between galaxies in the sample and randomly-distributed points with the same number density; however, in a periodic cubic box, this value is equal to $RR(r)$. $RR(r)$ itself is calculated very slightly differently; the $\frac{N(N-1)}{2}$ term, representing the total number of pairs among $N$ galaxies across all of space, becomes $N_1N_2$, where $N_1$ is the total number of galaxies of one type and $N_2$ is the total number of the other type.

As for $GG(r)$, if the spatial distribution of the two tracers is the same, all of the $W$ tables are essentially the same, aside from $W^\textup{cc}$, $W^\textup{ss2}$, and $W^\textup{ss1}$ being twice as large due to differences in double-counting within a single set of points vs. across two sets of points. These three terms also have one $N\textup{cen/sat}$ value be taken from one tracer's HOD, and the other from that of the other tracer. Neither of the above statements apply to the censat term, which instead must be split into two to account for both combinations of tracers:
\begin{align}
    GG^\textup{cs}(r_p, \pi) = \frac{1}{T}\sum_{i,j} & \left(N_\textup{cen,1}(M_i)N_\textup{sat,2}(M_j)\right.\\
    &+ \left.N_\textup{sat,1}(M_i)N_\textup{cen,2}(M_j)\right)W_{ij}^\textup{cs}(r_p, \pi)\nonumber,
\end{align}
where the subscripts of 1 and 2 on the expected numbers label the HODs for the two different tracers.

Aside from $W$, the ss1 term is at first glance different from its autocorrelation counterpart: now we consider two independent Poisson distributions of galaxies (with $N_1N_2$ expected pairs rather than $N^2/2$). Moreover, rather than double-counting by a factor of $\frac{T(T-1)}{2}$, we double-count by a factor of $T^2-T$; there are $T^2$ pairs from one set of $T$ points to another, but if each point in the second set is positioned on top of a unique point in the first set (which is effectively the case, since we only use one set of satellite position points for each tracer), $T$ of the distances will be from one point to a point 0 distance away, and 0 is outside the range of $r_p$ values we consider. Therefore, each term in the sum is now $\frac{1}{T^2-T}N_1N_2W$, where before it was $\frac{2}{T(T-1)}\frac{N^2}{2}W$. It is not a coincidence that the constant factors are in fact the same. When $T=3$, this becomes $\frac{1}{6}N_1N_2W$ (where before it was $\frac{1}{6}N^2W$); that is, the only change is that one $N_\textup{sat}$ must be taken from each relevant satellite HOD.

In the case where the HOD functions are the same and in the limit of a large number of galaxies, the correlation function is the same as the autocorrelation case: the factors of 2 in the $W$ tables and the additional censat term cancel with the approximately-twice-as-large $RR$ term.

The situation is more complicated if the two tracers have different spatial distributions for their satellites. In our investigation, this is the case for ELGs. It is necessary to use a separate set of satellite position points for any tracer with differently-distributed satellites, and a separate set of $W$ tables must be calculated for any unique combination of these sets of positions. In our case, one set of $W$ tables is used for LRG and QSO autocorrelation, as well as LRG-QSO cross-correlation; one set is used for ELG autocorrelation; and one set is used for cross-correlation between ELGs and LRGs or QSOs.

The case of ELG-LRG (or, equivalently, ELG-QSO) cross-correlation must be handled differently to the other cross-correlations specifically when calculating the satsat terms. This is because, when there is one satellite position point per halo in the autocorrelation case, every pair of points corresponds to a two-halo pair, and so the $W^\textup{ss2}$ calculation is separable from the $W^\textup{ss1}$ calculation. However, when there is at least one satellite position point of each tracer type per halo, at least one of the pairs from each point will be to a point of the other tracer type in the same halo, which is part of the one-halo term. Therefore, it is not possible to perform the $W^\textup{ss2}$ tabulation independently. Fortunately, however, when there is one satellite position point of each tracer type per halo ($T=1$), there is exactly one inter-halo pair per halo and exactly one pair for each pair of halos. The terms have the same constant factors and therefore may be combined, much as we did for the censat 1-halo and 2-halo case in calculating the autocorrelation. All in all, the $GG$ term for the cross-correlation in the case of two different satellite spatial distributions is as follows (setting $T=1$ in all cases):
\begin{alignat}{2}
    GG(r_p,\pi) &=\ \mathrlap{\sum_{i,j}N_\textup{cen,1}(M_i)N_\textup{cen,2}(M_j)W_{ij}^\textup{cc}(r_p,\pi)}\\
    &+\ \sum_{i,j}&&(N_\textup{cen,1}(M_i)N_\textup{sat,2}(M_j)\nonumber\\
    &&&+ N_\textup{sat,1}(M_i)N_\textup{cen,2}(M_j))W_{ij}^\textup{cs}(r_p,\pi)\nonumber\\
    &+\ \sum_{i,j}&&N_\textup{sat,1}(M_i)N_\textup{sat,2}(M_j)W_{ij}^\textup{ss}(r_p,\pi)\nonumber,
\end{alignat}
where $W^\textup{ss}$ is calculated by tabulating the distances between two sets of satellite position points, each with $T=1$ satellite position per halo, one of which uses the spatial distribution of one tracer and the other of which uses that of the other tracer.

\subsection{Conformity calculation}
Auto- and cross-correlation functions for sets of galaxies including ELG conformity --- which, at its core, entails using two different satellite HODs for ELGs, one of which is used when the satellite is around a central ELG, and the other of which is used around a central of a different type --- may also be calculated using our implementation of the tabulation method, with one important caveat which is discussed below. The key insight which allows this is that the chance of a halo of a particular mass hosting a satellite galaxy of a particular tracer type is dependent only upon the halo's mass (the HOD assumption) and the tracer type of the central galaxy in the halo (conformity), and the chance of the central galaxy in the halo being a certain tracer type is also only dependent upon the mass. Therefore, the expected number of ELG satellites in a halo of a particular mass is the expected number of ELG satellites surrounding a non-ELG (which may be an LRG, QSO, or non-tracer) (henceforth $N_\textup{sat,ELG}^{EL}$) times the chance the halo hosts a central non-ELG, plus the expected number of ELG satellites surrounding an ELG (henceforth $N_\textup{sat,ELG}^{EE}$) times the chance the halo hosts a central ELG. This can be calculated independently for each mass bin, just as the expected number of (central or satellite) galaxies is used independently for each mass bin in the tabulation method for the vanilla HOD model.

Note that the above only represents a change to the $N_\textup{sat}$ terms in the $GG$ calculation; the $W$ spatial distribution tables, which are independent of the expected number of galaxies per halo by design, are unaffected.

Exactly which version of $N_\textup{sat}$ should be used is dependent upon which term is being considered, both in terms of the censat/satsat splitting and whether we are considering ELG auto- or cross-correlation. We shall consider each term independently, first considering ELG autocorrelation and then ELG-LRG/QSO cross-correlation. For obvious reasons, no changes need be made when not considering ELGs.

No changes must be made to the cencen terms; the conformity model only impacts the satellite HODs. The ELG autocorrelation censat term is where we see the first major departure from the above method. Unlike in the baseline HOD model, we can no longer combine the 1-halo and 2-halo censat terms into one, because when considering ELG autocorrelation specifically, the chance of the ELG satellite orbiting an ELG central is 1 in the 1-halo term (i.e. the pair between an ELG satellite and an ELG central in the same halo), but not in the 2-halo term. In the 2-halo term, the chance is instead that a randomly-selected halo of the given mass will have an ELG central, which by definition equals $N_\textup{cen,ELG}$. Therefore, in the 1-halo case, the expected number of ELG satellites is simply $N_\textup{sat,ELG}^{EE}(M)$; but in the 2-halo case, it is as follows:
\begin{align}\label{n_sat_ELG_avg}
    N_\textup{sat,ELG}^\textup{avg}(M) \stackrel{\text{def}}{=}&\  N_\textup{sat,ELG}^{EE}(M)N_\textup{cen,ELG}(M) \\&+ N_\textup{sat,ELG}^{EL}(M)\left(1-N_\textup{cen,ELG}(M)\right),\nonumber
\end{align}
where the $M$ in question is that of the halo which contains the satellite galaxy.

The necessity of splitting the 1-halo and 2-halo censat terms in turn requires calculating the $W$ table for 1-halo and 2-halo terms. The 1-halo table is straightforward: similarly to $W^\textup{ss1}$, it may be calculated by simply tabulating the distances between the centre of a halo and a single satellite position point (using the ELG spatial distribution) within that halo, stacked over all halos. The 2-halo table cannot be calculated directly this way, but it may be found by calculating the combined 1-halo and 2-halo table as before, and then subtracting off the 1-halo table.

In the satsat 2-halo term, both $N_\textup{sat}$ use the $N_\textup{sat,ELG}^\textup{avg}$ value as above. For the 1-halo term, note that a potential galaxy-hosting halo has a chance of hosting a central ELG, in which case it will have on average $\frac{(N_\textup{sat,ELG}^{EE})^2}{2}$ satellite ELG pairs, and a chance of hosting a central non-ELG, in which case it will have on average $\frac{(N_\textup{sat,ELG}^{EL})^2}{2}$ satellite ELG pairs. Therefore, we may calculate the satsat 1-halo term using the following effective $N$:
\begin{align}
    \frac{(N^\textup{ss1}_\textup{sat,ELG}(M))^2}{2} \stackrel{\text{def}}{=}&\  \frac{(N_\textup{sat,ELG}^{EE}(M))^2}{2}N_\textup{cen,ELG}(M) \\&+ \frac{(N_\textup{sat,ELG}^{EL}(M))^2}{2}(1-N_\textup{cen,ELG}(M)).\nonumber
\end{align}

The cross-correlation between ELGs and LRGs/QSOs, fortunately, are simpler. The censat 1-halo term with central LRGs uses $N_\textup{sat,ELG}^{EL}$, and the 2-halo term with central LRGs uses $N^\textup{avg}_\textup{sat,ELG}$. Like before, the $W$ table for the 2-halo term may be evaluated by calculating the 1-halo term, calculating the combined term, and subtracting the former from the latter. Finally, the satsat 2-halo term and 1-halo term both use $N^\textup{avg}_\textup{sat,ELG}$, and therefore these may remain together in one term, as they are in the cross-correlation computation without conformity.

Calculating $RR$ with conformity is straightforward: $N$ in the case of ELGs (as seen in Equation \ref{RR_analytic}) is given by the sum of $N_\textup{cen,ELG}$ and $N_\textup{sat,ELG}^\textup{avg}$.

\subsection{Incorporating secondary biases}\label{sec:tabulation_2ndb}
The tabulation method allows for efficient computation of the galaxy clustering which arises from a given set of HOD parameters because these parameters are only used in the calculation of $\langle N_\textup{pair}(M_1,M_2)\rangle$, which is separable from the precomputed tables $f^{1h}$ and $f^{2h}$. Because (for a given halo mass) the HOD parameters are assumed to apply to all halos equally, the complicated structure of the halo positions within the simulation may be reduced to the spatial distribution function for each pair of halo masses, and the HOD parameters for a given halo mass may simply be applied to the spatial distribution function at that mass.

When incorporating secondary biases as we outline in section \ref{sec:introducing_2ndb}, we break the assumption that the HOD parameters apply to all halos equally. Some of the halos which contributed to the spatial distribution at a given halo mass will have different assembly history, and therefore (e.g.) a different $\log_{10}M^\textup{mod,cen}_\textup{cut}$, to others at the same mass. This means that attempting to fit a single value for $\log_{10}M_\textup{cut}$ based upon tables of halo mass based upon the above technique will lose the per-halo secondary bias information.

In our implementation, we solve this by treating the secondary bias terms presented in equation \ref{eq:2ndb_terms} not as modifications to the HOD parameters on a per-halo basis, but as modifications to the halo mass itself. That is:
\begin{align}
    \log_{10}M_h^\textup{mod,cen} \stackrel{\text{def}}{=} &\log_{10}M_h \\&- A_\textup{cen}(c^\textup{rank}-0.5) - B_\textup{cen}(\delta^\textup{rank}-0.5),\nonumber
\end{align}
for the halos when used in a central-galaxy context, and the equivalent with $A_\textup{sat},\ B_\textup{sat}$ when used in a satellite context. It can be seen that substituting the above value into a central HOD function has the same effect as using the unmodified halo mass and substituting the HOD parameter $\log_{10}M^\textup{mod,cen}_\textup{cut}$, and likewise for the satellite HOD function. It is this modified mass which we tabulate to compute the $W$ tables and use to calculate $\langle N_\textup{pair}(M_1,M_2)\rangle$, rather than the ordinary mass: $M_h^\textup{mod,cen}$ is used for $W^\textup{cc}$ and the central mass index in $W^\textup{cs}$, while $M_h^\textup{mod,sat}$ is used for the other $W^\textup{cs}$ mass index as well as the $W^\textup{ss}$ tables. A side effect of this is that $W^\textup{cs1}$ is no longer necessarily diagonal, since the modified central mass of a halo may be different to its modified satellite mass if $A_\textup{cen},\ B_\textup{cen}\neq A_\textup{sat},\ B_\textup{sat}$. The same is true for $W^\textup{ss1}$ in the cross-correlation case.

This implementation is the reason for the two values of $\log M_\textup{cut}^\textup{mod}$ we introduce in equation \ref{eq:2ndb_terms}, as opposed to the one used by \cite{Yuan2021_AbacusHOD}. Our formulation of the satellite HOD is only equivalent to using an unmodified halo mass and accordingly modified HOD parameters if the modification to the halo mass is consistent throughout the satellite HOD equation. It is also why we use the same set of bias parameters for LRGs and QSOs: because these two tracer types use the same $W$ tables, the two are treated as having the same set of modified halo masses. In principle, a different set of modified halo masses could be used for the two, which would then necessitate having separate spatial distribution tables for each of the six auto- and cross-correlations. This was not investigated due to resource limitations.

One major limitation of the above method is that the secondary bias parameters are not separable from the precomputed spatial distribution tables, in contrast with the HOD parameters which only contribute to $\langle N_\textup{pair}(M_1,M_2)\rangle$. This means that, while they may be incorporated into the clustering calculations (and accordingly accounted for when fitting HOD parameters), this must be done so during the precomputation step, and therefore they cannot be fit like the HOD parameters. A potential solution is to compute the spatial distributions $f$ not only as functions $f(\mathbf{r};M_1,M_2)$, but as functions $f(\mathbf{r};M_1,M_2,c^\textup{rank},\delta^\textup{rank})$. In practice, this would entail using 6-dimensional $W$ tables rather than 4: two dimensions for $r_p$ and $\pi$, two for the (unmodified) halo mass indices, and one each for $c^\textup{rank}$ and $\delta^\textup{rank}$. In this way, the $A_\textup{cen},\ B_\textup{cen},\ A_\textup{sat},\ B_\textup{sat}$ tetrad would be separated from the precomputed tables and could therefore be fit efficiently, as long as shot noise in the higher-dimensional tables is not a limiting factor. Doing so is outside the scope of this investigation.

\section{Analysis of the mocks}\label{section:analysis}
\subsection{Methods}\label{sec:mock_methods}
To fit our HOD functions to observational data, we attempt to match the projected two-point correlation functions and galaxy number density produced by the mock with those measured by DESI. We use values obtained from the DESI DR1 dataset \citep{DESI_DR1}, and specifically from the LSS catalogs \citep{LSSCatalogs.Ross.2025}. DR1 incorporates observations from May 2021 to June 2022, with a spectroscopic data processing pipeline described in \cite{Spectro.Pipeline.Guy.2023}.
In all cases we only take galaxies in the $z \in [0.8,1.1]$ redshift range, as this range contains a good overlap of all three tracers. This redshift range includes 859,822 LRGs, 1,016,365 ELGs, and 43,846 QSOs \citep{RosadoMarin26}.

Mocks are made out of the FLAMINGO simulations \citep{FLAMINGO_intro,FLAMINGO_calibration_23,FLAMINGO_data_release_26}, and in particular the \texttt{L1\_m8\_DMO} simulation. This simulation has a boxsize with a comoving length of 1~Gpc, $3600^3$ CDM particles (each with a mass of $8.40 \times 10^8\ \mathrm{M}_\odot$) and $2000^3$ massive neutrino particles modelled using the $\delta f$ method of \citet{elbers_deltaf}. This simulation uses the D3A cosmology, which is specified in table 4 of \cite{FLAMINGO_intro}; other parameters of the simulation are specified in table 3 of the same paper.

From this simulation, we create mocks from the snapshot at $z=0.8$, which has a full halo catalogue made from HBT-HERONS \citep{ForouharMoreno25} and post-processed with SOAP \citep{soap-hbt}. Only field halos were considered for the assignment of galaxies; the existence or nonexistence of subhalos in any particular halo was ignored.

The 2-point correlation functions (2PCFs) of the DESI DR1 catalogues were calculated using \texttt{Corrfunc} \citep{Sinha_2019}. The covariance was calculated using 60 jackknife subsamples.

We examine four models:
\begin{itemize}
    \item The baseline model considers all three of the DESI dark-time tracers, i.e. LRGs, ELGs, and QSOs. Here, we fit the 18 standard HOD parameters describing the central and satellite HODs of these tracers as described in equations \ref{eq:n_cen_lrg}-\ref{eq:n_sat_qso}. We fit these to observational data consisting of the three tracers' 2PCF autocorrelations and cross-correlations and number densities.
    \item  We also examine a model which does not consider ELGs, instead only fitting to LRG and QSO auto- and cross-correlations and number densities. 
    \item The third model extends the baseline model to incorporate ELG conformity through the inclusion of a $\log M_{1_{EE},\textup{ELG}}$ parameter, as is discussed in section \ref{sec:conformity}.
    \item  Finally, we further extend the conformity model to include two secondary bias parameters, $B_\textup{cen,ELG}$ and $B_\textup{sat,ELG}$, which modulate the effect of environmental overdensity on a halo's effective mass when considering central and satellite ELGs respectively, as described in section \ref{sec:introducing_2ndb}.
\end{itemize}

The two bias parameters in the latter model were partially chosen due to technical limitations. As our implementation of the tabulation method does not allow us to quickly change secondary bias parameters like it does the other HOD parameters, it is not feasible to have a large number of bias parameters to fit alongside the HOD parameters. For this reason, we limit ourselves to two. Because (as is elaborated upon in section \ref{sec:results}) it is possible to fit to LRGs and QSOs without incorporating any extensions to the baseline model, we focus our attention on bias parameters which affect ELGs. The bias parameter of choice, environmental overdensity, was chosen following the results of \cite{hadzhiyska_bias_parameter_choice}: for the case of ELGs around $z=1.0$, both environmental overdensity and shear perform well as single halo properties to account for the effects of secondary bias. In our case, environmental overdensity is somewhat easier to calculate than shear, and so it was chosen as the single secondary property to account for with bias parameters.

In all cases, for the 2PCFs, we fit to 8 logarithmically-spaced bins spanning from 1.22 to 45~Mpc~$h^{-1}$. For number density, we use $n_\textup{LRG} = n_\textup{ELG} = 4\times10^{-4}\,h^3\textup{Mpc}^{-3}$, $n_\textup{QSO} = 2\times10^{-5}\,h^3\textup{Mpc}^{-3}$, in accordance with Figure 4 of \cite{desi_dr2_bao}. The exact number densities do not end up making a significant difference; initial tests indicated that the goodness-of-fit was not sensitive to small changes in the number densities used to fit the data.

\subsubsection{Fitting procedure}
In models without secondary bias, we use a two-step method to examine the parameter space. First, we explore it with a Markov Chain Monte-Carlo (MCMC) sampler, which we run for 300,000 steps (before discarding burn-in) on 64 walkers. For this, we use the \texttt{emcee} implementation of MCMC sampling \citep{emcee_Foreman_Mackey_2013}. Then, to find the maximum-likelihood point, we use the Covariance Matrix Adaptation - Evolution Strategy as implemented in \texttt{stochopy} \citep{stochopy_luu_2023_8007841}, with an initial guess centred around the point in the MCMC chain which achieved the maximum likelihood (see section \ref{sec:likelihood_function} for the likelihood function). Both the sampled chains and the best-fit values are considered in the analysis below.

When incorporating secondary bias, we perform a nested optimisation process to choose the best-fit bias parameters. This entails optimising over the two-dimensional space of bias parameters, where at each step in the optimisation, we redo the paircounting procedure and find the maximum-likelihood HOD parameters using the tabulation method. Once optimal bias parameters have been found in this manner, they may then be fixed, and the remaining parameter space explored with an MCMC sampler as above.

An attempt was made to perform a three-step approach. In this approach, the optimal HOD parameters were found given zero secondary bias, then these HOD parameters were fixed and the optimal bias parameters found with these HOD parameters (in which the correlation function of the mock was calculated via direct computation from a mock produced with these parameters), and finally the bias parameters fixed once again and the best HOD parameters found with these bias parameters fixed. This approach failed because when optimal HOD parameters were found with zero bias, the optimal bias parameters given those HOD parameters were zero. As such, it does not appear to be possible to treat the HOD parameters and the bias parameters separately in the fitting procedure; one must fit both at the same time to find the optimal parameters.

\subsubsection{Likelihood function}\label{sec:likelihood_function}
Our probability function is as follows, largely following that of \cite{Yuan2021_AbacusHOD}:
\begin{align}
    \chi^2 =& \sum_{i,j}\chi^2_{w_p,i,j}
    + \sum_{i} \chi^2_{n_g,i}
    +\chi^2_{p_\textup{cen}},
\end{align}
where $i$ and $j$ run over all applicable tracers (typically LRGs, ELGs, and QSOs). In the above, $\chi^2_{w_p,i,j}$ is the distance between the mock projected correlation function and that of the data for a given pair of tracers $i$ and $j$, calculated as follows:
\begin{align}
    \chi^2_{w_p} = (w_\textup{p,mock} - w_\textup{p,data})^TC^{-1}(w_\textup{p,mock} - w_\textup{p,data}).
\end{align}
Here, $w_\textup{p,mock}$ and $w_\textup{p,data}$ are arrays of the projected correlation function at a specific set of $r_p$ values for the mock and the observational data respectively, and $C$ is the jackknife covariance matrix for $w_\textup{p,data}$. We ignore the equivalent covariance for the mock catalogue, as it is assumed to be small in comparison.

In the second term, $\chi^2_{n_g,i}$ represents the difference in the galaxy number density predicted by the mock and that observed, for a given tracer type $i$. It is defined as follows:
\begin{align}
    \chi^2_{n_g} =  \left\{\begin{matrix}
\left(\frac{n_\textup{mock}-n_\textup{data}}{\sigma_n}\right) & (n_\textup{mock} \leq n_\textup{data}\ \textup{or for QSOs}) \\
0 & (n_\textup{mock}>n_\textup{data}\ \textup{for non-QSOs}). \\
\end{matrix}\right. 
\end{align}
Here, $n_\textup{mock}$ is the number density of galaxies of the given tracer type produced by the mock, $n_\textup{data}$ is the equivalent number density in the observational data, and $\sigma_n$ is a value roughly corresponding to the uncertainty in the number density. \cite{Yuan2021_AbacusHOD} uses a ``rather lenient'' $\sigma_n = 4.0 \times 10^{-5}\ \textup{Mpc}^{-3}h^3$; we find this is too lenient, allowing the mock to make too few galaxies in an attempt to decrease $\chi^2_{w_p}$ in certain models, and so we decrease this value to $10^{-6}\ \textup{Mpc}^{-3}h^3$.

The reason for the asymmetric form of $\chi^2_{n_g}$ in the case of LRGs and ELGs is that we do not assume that the survey is complete: there may be LRGs and ELGs which exist but are not accounted for in the $n_\textup{data}$ value. As such, we do not penalise a point in HOD parameter space for producing too many of the tracer type, under the assumption that the discrepancy may be accounted for by survey incompleteness (see section \ref{sec:hod_baseline_model} for how incompleteness is incorporated into the mock itself). On the other hand, a point in parameter space which produces too few galaxies is considered unphysical, and so we penalise it. QSOs are penalised regardless of whether there are too few or too many in the mock; this is done because the QSO sample is assumed to be within an order-of-magnitude of completeness \citep{desicollaboration2016desiexperimentisciencetargeting}, and because it eases degeneracy between the QSO HOD parameters, especially $p_\textup{max}$. In practice, variations in the assumed data number density of QSOs do not strongly affect the difficulty of fitting them, mostly due to said degeneracies.

Finally, $\chi^2_{p_\textup{cen}}$ is a term which (heavily) penalises points in parameter space for which the sum of central HODs across all tracers exceeds 1 (i.e. those that give a greater-than-1 summed probability of a halo hosting a central galaxy). This is defined as follows:
\begin{align}
    E_i &= \max\Big(\sum_{j}n_\textup{cen}^j(M_i),1\Big)-1,\\
    \chi^2_{p_\textup{cen}} &= E^TE \times 10^7,
\end{align}
where $i$ runs over a set of mass bins and $j$ runs over all applicable tracers. The value of $10^7$ is intended to be sufficiently high to strongly penalise models which have a total central occupation probability greater than 1 in any mass bin, keeping them out of the valid parameter space. The set of mass bins used here may be arbitrary, as long as it is sufficiently fine-grained to cover the entire range of halo masses; we use 90 logarithmically-spaced bins between $M=10^{10}$ and $10^{16}~\mathrm{M}_\odot~h^{-1}$. 

It should be noted that the form of the LRG central HOD function itself (equation \ref{eq:n_cen_lrg}) does not determine the LRG central occupancy fraction, due to the lack of a $p_\textup{max}$ parameter for reasons related to incompleteness given in section \ref{sec:hod_baseline_model}. An (implicit or explicit) $p_\textup{max}$ parameter between 0 and 1 for LRGs must be assumed with the given HOD functions, because otherwise the central occupation fraction of LRGs at high-mass halos is approximately unity, leaving no room for QSOs; however, such a parameter is not explicit in our set of parameters. We account for this by noting that the number of LRGs is bounded below because their total number density must be equal to or (when allowing for survey incompleteness) greater than the observed number density. Because the total number density of LRGs is directly proportional to $n_\textup{cen}^\textup{LRG}$, it is proportional to an implicit $p_\textup{max}$ parameter; for the purpose of calculating $\chi^2_{p_\textup{cen}}$, therefore, we multiply $n_\textup{cen}^\textup{LRG}$ by the ratio of the observed number density of LRGs and that predicted by the mock. If the sum of this value with $n_\textup{cen}^\textup{ELG}$ and $n_\textup{cen}^\textup{QSO}$ exceeds 1, it means that an excess central probability cannot be accounted for by assuming a lower central LRG fraction; otherwise, it can, and we impose no penalty.

\subsubsection{Priors}
Where reasonable, the priors on the HOD parameters are uniform and uninformative. In certain cases, the prior bounds are set by physical constraints (for example, $p_\textup{max}$ is necessarily between 0 and 1); otherwise, they are chosen to be reasonably broad.

Two instances of informative Gaussian priors are used. One is for the LRG value of $\kappa$. Initial testing revealed that this value tends to be poorly constrained by $w_p$, an observation which can also be seen in e.g. \cite{Yuan2021_AbacusHOD}, in which the LRG $\kappa$ posterior from the $w_p$ fit is little different from the prior. For this reason, and following their example, we give a Gaussian prior on this parameter with mean 0.5 and standard deviation 0.2.

The other is the ELG value of $\alpha$, specifically in the model with ELG conformity. The purpose of our model of ELG conformity is to provide an alternate region of parameter space which allows for a substantial number of ELGs with low separation, which is otherwise achievable with an unphysically low $\alpha$. A reasonable physical prior limit on $\alpha$ to reduce degeneracy between it and conformity is calculated in \cite{yuan2023unravelingemissionlinegalaxy}, and estimated to be between 0.8 and 1.2; therefore, we impose a Gaussian prior on $\alpha$ with mean 1.0 and standard deviation 0.2.

A full summary of the parameters and their priors is given in Table \ref{tab:results_table}.

\subsection{Results of fitting to observational data}\label{sec:results}
\begin{table*}
\centering
\caption{Summary of the results of the sampling and fitting of the four models. All masses are in units of $\mathrm{M}_\odot~h^{-1}$. In each model, for every applicable parameter, we show the posterior mean, the 1-sigma marginalised errors, and (in brackets) the best-fit value. The exceptions are the secondary bias terms $B_\textup{cen,ELG}$ and $B_\textup{sat,ELG}$, for which we only show the best-fit value. The table also displays the priors on each parameter; note that $\alpha_\textup{ELG}$'s prior is uniform in the baseline model (without conformity), but uses a normal distribution when conformity is introduced (in both the ``With ELG conformity'' and ``With secondary bias'' models), following \protect\cite{yuan2023unravelingemissionlinegalaxy}. Finally, the goodness-of-fit of the best-fit parameter values for each model is shown, represented by the $\chi^2$ divided by the number of degrees of freedom. For the model without ELGs, this value is reasonably low at 1.1. Models with ELGs all have significantly worse fits, although including conformity and secondary bias both increase the goodness-of-fit despite the decrease in degrees of freedom from the additional parameters.}
\label{tab:results_table}
\begin{tabular}{cccccc}
\hline
Parameter                               & Prior                                      & LRGs+QSOs only                             & Baseline                        & With ELG conformity             & With secondary bias             \\ \hline
$\log M_{\textup{cut,LRG}}$             & $\mathcal{U}(10, 16)$                      & $12.74^{+0.02}_{-0.04} (12.70)$            & $12.76^{+0.04}_{-0.06} (12.71)$ & $12.74^{+0.02}_{-0.04} (12.72)$ & $12.72^{+0.01}_{-0.02} (12.72)$ \\
$\log M_{\textup{1,LRG}}$               & $\mathcal{U}(10, 16)$                      & $13.86^{+0.03}_{-0.03} (13.87)$            & $13.82^{+0.04}_{-0.05} (13.80)$ & $13.87^{+0.04}_{-0.05} (13.87)$ & $13.83^{+0.05}_{-0.04} (13.84)$ \\
$\sigma_\textup{LRG}$                   & $\mathcal{U}(0, 5)$                        & $0.06^{+0.03}_{-0.06} (1.2\times 10^{-5})$ & $0.15^{+0.07}_{-0.07} (0.063)$  & $0.09^{+0.04}_{-0.07} (0.029)$  & $0.07^{+0.03}_{-0.05} (0.025)$  \\
$\alpha_\textup{LRG}$                   & $\mathcal{U}(0, 5)$                        & $1.5^{+0.1}_{-0.1} (1.56)$                 & $1.40^{+0.09}_{-0.08} (1.41)$   & $1.56^{+0.11}_{-0.11} (1.59)$   & $1.5^{+0.1}_{-0.1} (1.49)$      \\
$\kappa_\textup{LRG}$                   & $\mathcal{N}(0.5, 0.2)$                    & $0.5^{+0.2}_{-0.2} (0.50)$                 & $0.5^{+0.2}_{-0.2} (0.49)$      & $0.5^{+0.2}_{-0.2} (0.50)$      & $0.5^{+0.2}_{-0.2} (0.49)$      \\ \hline
$\log M_{\textup{cut,QSO}}$             & $\mathcal{U}(10, 16)$                      & $14.6^{+0.5}_{-0.4} (14.83)$               & $14.6^{+0.5}_{-0.5} (14.37)$    & $14.6^{+0.4}_{-0.3} (14.72)$    & $12.6^{+0.3}_{-0.3} (14.52)$    \\
$\log M_{\textup{1,QSO}}$               & $\mathcal{U}(10, 16)$                      & $15.3^{+0.5}_{-0.4} (16.00)$               & $15.4^{+0.4}_{-0.4} (14.74)$    & $15.1^{+0.6}_{-0.3} (16.00)$    & $15.5^{+0.3}_{-0.3} (16.00)$    \\
$\sigma_\textup{QSO}$                   & $\mathcal{U}(0, 5)$                        & $1.01^{+0.11}_{-0.08} (1.09)$              & $1.02^{+0.11}_{-0.09} (0.99)$   & $1.02^{+0.08}_{-0.07} (1.07)$   & $0.4^{+0.2}_{-0.2} (1.02)$      \\
$\alpha_\textup{QSO}$                   & $\mathcal{U}(0, 5)$                        & $0.9^{+0.2}_{-0.5} (0.51)$                 & $0.9^{+0.2}_{-0.4} (0.23)$      & $1.0^{+0.4}_{-0.7} (0.52)$      & $1.1^{+0.3}_{-0.4} (0.54)$      \\
$\kappa_\textup{QSO}$                   & $\mathcal{U}(0, 5)$                        & $0.421^{+0.008}_{-0.415} (0.13)$           & $0.3^{+0.2}_{-0.3} (0.39)$      & $0.4^{+0.2}_{-0.4} (0.18)$      & $2.5^{+1.4}_{-1.6} (0.28)$      \\
$p_\textup{max,QSO}$                    & $\mathcal{U}(0, 1)$                        & $0.16^{+0.04}_{-0.10} (0.22)$              & $0.20^{+0.08}_{-0.14} (0.18)$   & $0.19^{+0.06}_{-0.10} (0.20)$   & $0.016^{+0.08}_{-0.1} (0.16)$   \\ \hline
$\log M_{\textup{cut,ELG}}$             & $\mathcal{U}(10, 16)$                      & /                                          & $11.7^{+0.2}_{-0.2} (10.72)$    & $11.4^{+0.1}_{-0.1} (11.40)$    & $11.24^{+0.04}_{-0.06} (11.83)$ \\
$\log M_{\textup{1,ELG}}$               & $\mathcal{U}(10, 16)$                      & /                                          & $15.5^{+0.4}_{-0.3} (11.78)$    & $14.6^{+1.0}_{-0.8} (13.00)$    & $15.0^{+0.8}_{-0.5} (16.00)$    \\
$\log M_{\textup{1}_{EE}\textup{,ELG}}$ & $\mathcal{U}(10, 16)$                      & /                                          & /                               & $10.2^{+0.1}_{-0.2} (10.00)$    & $10.6^{+0.4}_{-0.4} (12.92)$    \\
$\sigma_\textup{ELG}$                   & $\mathcal{U}(0, 5)$                        & /                                          & $0.6^{+0.3}_{-0.6} (2.00)$      & $0.7^{+0.1}_{-0.1} (0.75)$      & $0.39^{+0.09}_{-0.09} (0.10)$   \\
$\alpha_\textup{ELG}$                   & $\mathcal{U}(0, 5)$, $\mathcal{N}(1, 0.2)$ & /                                          & $0.46^{0.06}_{-0.07} (0.00)$    & $0.7^{+0.1}_{-0.1} (0.51)$      & $1.0^{+0.2}_{-0.2} (0.29)$      \\
$\kappa_\textup{ELG}$                   & $\mathcal{U}(0, 5)$                        & /                                          & $0.04^{+0.01}_{-0.01} (4.51)$   & $0.6^{+0.2}_{-0.3} (0.055)$     & $0.6^{+0.3}_{-0.5} (0.033)$     \\
$\gamma_\textup{ELG}$                   & $\mathcal{U}(0, 100)$                      & /                                          & $52^{+32}_{-33} (5.7)$          & $1.0^{+0.5}_{-0.7} (66)$        & $59^{+21}_{-19} (54)$           \\
$p_\textup{max,ELG}$                    & $\mathcal{U}(0, 1)$                        & /                                          & $0.7^{+0.3}_{-0.1} (1.00)$      & $0.92^{+0.08}_{-0.05} (0.94)$   & $0.5^{+0.1}_{-0.2} (0.99)$      \\
$B_\textup{cen,ELG}$                    & $\mathcal{U}(-1, 1)$                       & /                                          & /                               & /                               & 0.042                           \\
$B_\textup{sat,ELG}$                    & $\mathcal{U}(-1, 1)$                       & /                                          & /                               & /                               & -0.099                          \\ \hline
$\chi^2 / \textup{D.O.F.}$              & /                                          & 1.1                                        & 2.7                             & 2.3                             & 2.2                            
\end{tabular}
\end{table*}
Table \ref{tab:results_table} shows the results of fitting the HOD parameters to observational data for each model, including the posterior mean, 1-sigma marginalised errors, and best-fit value for each parameter besides the secondary bias parameters. As can be seen from the $\chi^2/\textup{D.O.F.}$ values, the goodness-of-fit is very reasonable when ELGs are excluded, though it becomes poor in any model with ELGs. This is in part due to the highly constraining power of the DESI DR1 data; similar investigations involving fitting LRG, ELG, and QSO auto- and cross-correlations to eBOSS data have resulted in models with $\chi^2/\textup{D.O.F.}$ roughly equal to 1 (as seen in \citealt{Yuan2021_AbacusHOD}). However, the more complicated models with ELG conformity and secondary bias do have better goodness-of-fit; including ELG conformity substantially reduces the $\chi^2$ from 2.7 times the number of degrees of freedom to 2.3, and including secondary bias alongside ELG conformity further reduces this to 2.2, despite the decrease in the number of degrees of freedom in these models from the greater number of parameters.

It is not obvious what changes must be made to get the $\chi^2 / \textup{D.O.F.}$ value close to 1 when including ELGs. In \cite{yuan2023unravelingemissionlinegalaxy}, which similarly struggled to reach a satisfying goodness-of-fit when fitting LRG and ELG auto- and cross-correlations, the authors supposed that a possible culprit could be that one needs to consider the full covariance matrix in the likelihood function; we have done so in this investigation, but do not find a better fit. The authors also note that their investigation ignores redshift evolution, which is also the case for our investigation; it may be that accounting for this in the model is necessary to achieve a reasonable goodness-of-fit. Alternatively, it may simply be the case that the current HOD model for ELGs is too limiting and fails to approximate reality in the face of highly-constraining data. It should be said that our treatment of secondary bias is rather crude, with only the local overdensity of halos accounted for, and only in the case of ELGs. It may be that a more careful treatment of secondary biases, possibly including halo concentration and shear, is necessary for achieving a better goodness-of-fit. To do so would almost certainly require incorporating the secondary bias parameters fully into the halo tabulation method such that they may be fit alongside the other parameters, as is discussed at the end of section \ref{sec:tabulation_2ndb}.

\begin{figure}
    \centering
    \includegraphics[width=\linewidth]{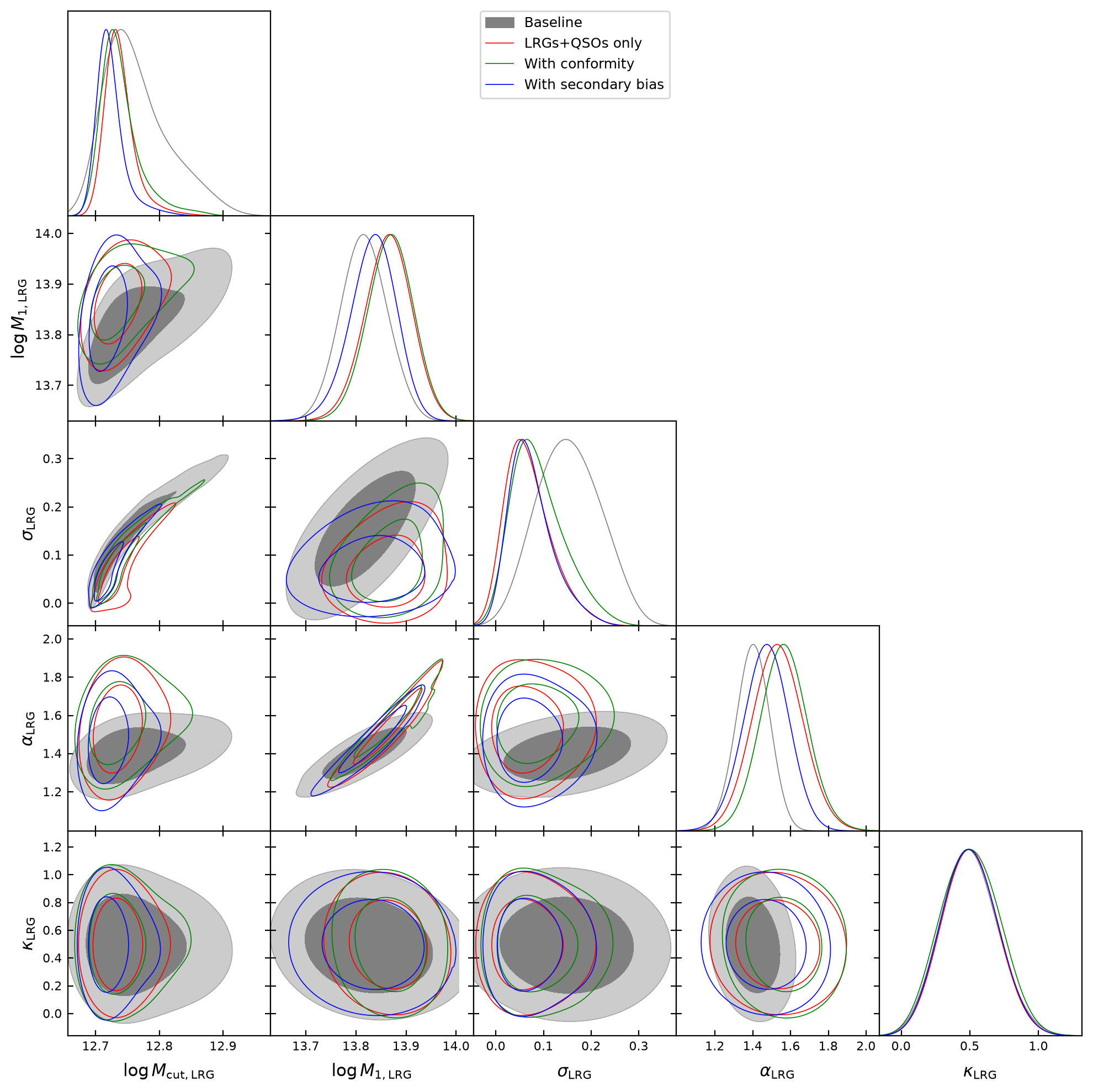}
    \caption{Posteriors of the LRG parameters when fit to observational data under the four models. The baseline model (all three tracers, no conformity or secondary bias) has filled contours, coloured grey; other contours correspond to the other three models (LRGs+QSOs only, baseline+ELG conformity, baseline+ELG conformity+secondary bias).}
    \label{fig:lrg_posteriors}
\end{figure}

\begin{figure}
    \centering
    \includegraphics[width=\linewidth]{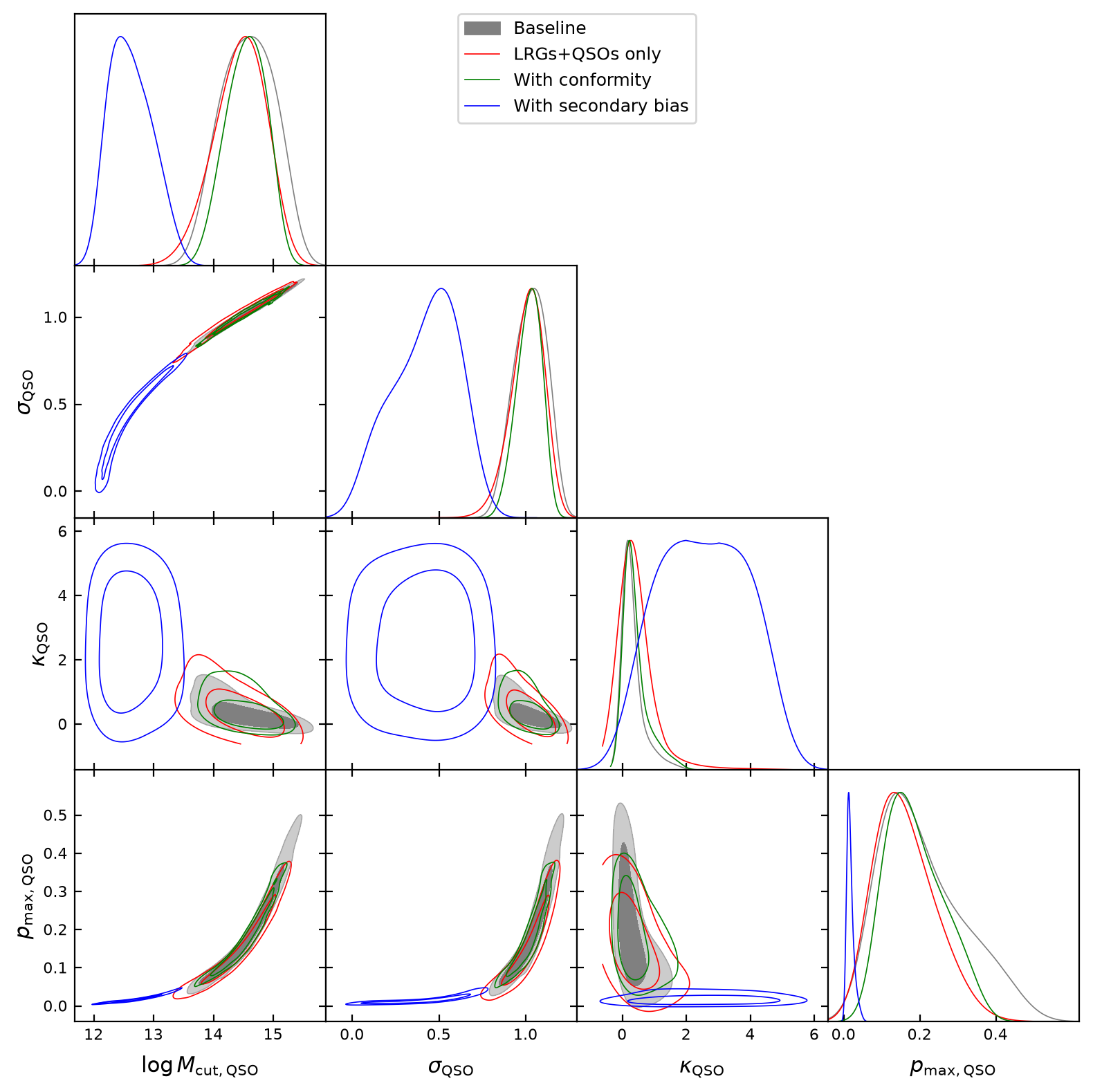}
    \caption{Posteriors of the QSO parameters when fit to observational data under the four models. The baseline model (all three tracers, no conformity or secondary bias) has filled contours, coloured grey; other contours correspond to the other three models (LRGs+QSOs only, baseline+ELG conformity, baseline+ELG conformity+secondary bias). Only some of the QSO parameters are shown; the posteriors of the others are generally consistent across all models.}
    \label{fig:qso_posteriors}
\end{figure}

\begin{figure}
    \centering
    \includegraphics[width=\linewidth]{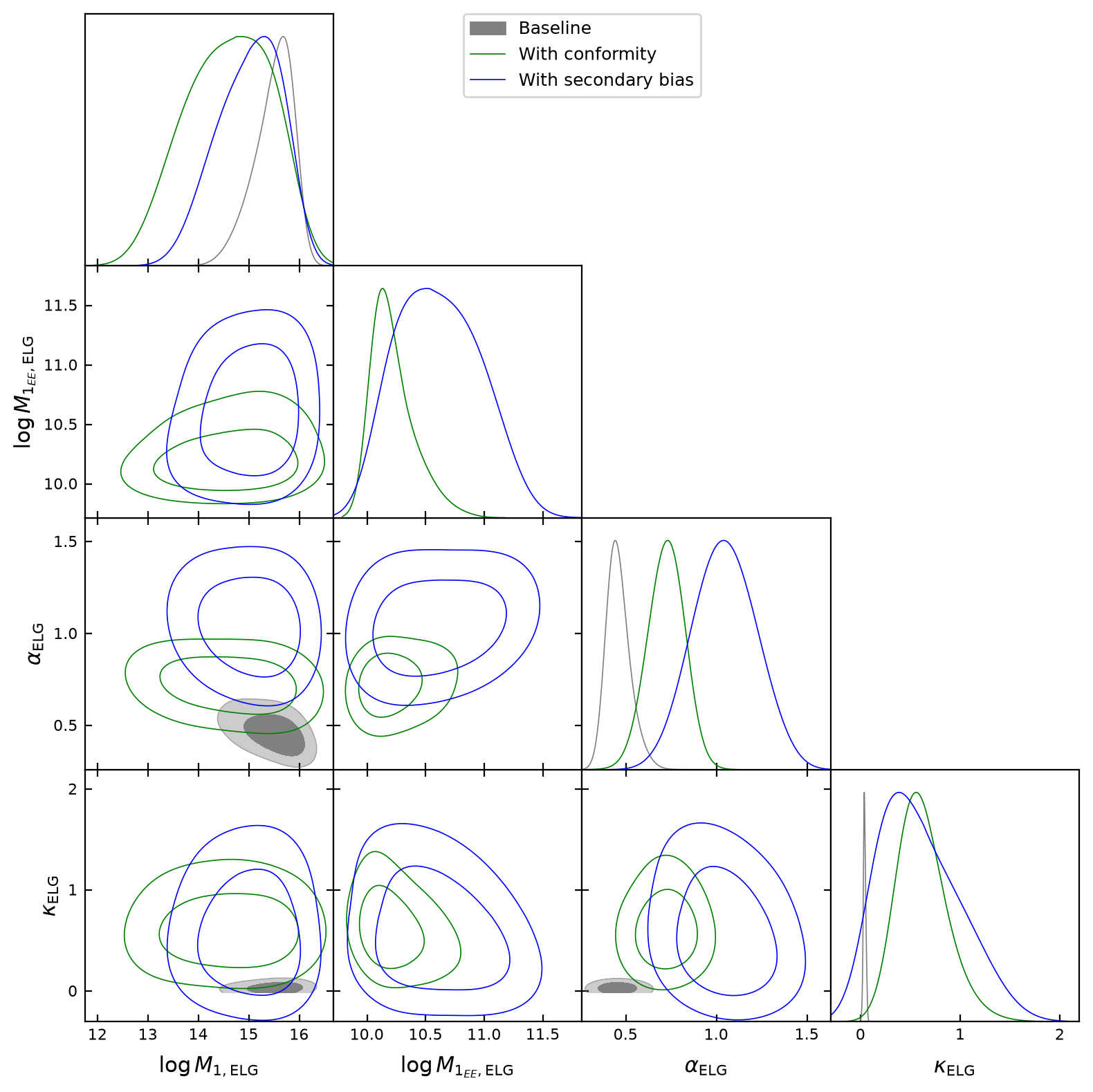}
    \caption{Posteriors of the ELG parameters when fit to observational data under the three applicable models. The baseline model (all three tracers, no conformity or secondary bias) has filled contours, coloured grey; other contours correspond to the other two applicable models (baseline+ELG conformity and baseline+ELG conformity+secondary bias). The specific parameters shown are those which are most impacted by the inclusion of ELG conformity. Note that the baseline model has no parameter $\log M_{1_{EE},\textup{ELG}}$, and therefore its contours do not appear in sections of the plot which show this parameter.}
    \label{fig:elg_posteriors}
\end{figure}

In Figures \ref{fig:lrg_posteriors}, \ref{fig:qso_posteriors}, and \ref{fig:elg_posteriors}, we examine the marginalised posteriors for the three tracers in the four models. Figure \ref{fig:lrg_posteriors} showcases the LRG parameters, and here it can be seen that the models are all essentially consistent with one another in terms of the LRG HODs. This is not necessarily surprising, as none of the models treat LRGs differently; however, it is not a foregone conclusion, because the same is not true for QSOs. LRGs are also notable for generally having the strongest constraints on the parameters, particularly the $\log M$ parameters. This is in part due to a strong preference for low $\sigma_\textup{LRG}$ (as can especially be seen in the best-fit values in table \ref{tab:results_table}), which results in a sharp cutoff for central LRGs below a certain halo mass. This in turn results in small differences in $\textup{log}M_\textup{cut,LRG}$ substantially changing the set of halos which host LRGs. On the other hand, $\kappa_\textup{LRG}$ is entirely determined by the prior, justifying the use of an informative Gaussian prior rather than the uniform priors used for almost all other parameters.

The posteriors for the QSO parameters are showcased in Figure \ref{fig:qso_posteriors}. This figure only displays the posteriors which substantially differ between the models. In particular, we observe that the secondary-bias model is that which is most different from the others, all of which are roughly consistent. This is striking because the secondary biases in our implementation only affect the effective mass of halos with regards to ELGs, rather than QSOs. In models other than the secondary-bias model, QSOs preferentially occupy the centres of high-mass halos, while in the secondary-bias model the relative number of QSOs in the centres of low-mass halos is much greater. It is possible that ELGs and QSOs ``compete'' for the occupation of the centres of lower-mass halos, and the existence of ELG secondary bias (which tends to dilute the range of true halo masses which host a central ELG) allows for an increase in the proportion of QSOs which occupy the centres of lower-mass halos which would otherwise be restricted to ELGs. This may be investigated using gas simulations which are able to distinguish between star-forming galaxies and AGN.

Figure \ref{fig:elg_posteriors} shows the posteriors of selected ELG parameters. The showcased parameters are those which are most strongly affected by the choice of model, in particular those which are affected by the inclusion of ELG conformity. It is worth noting that the posterior mean parameters for ELGs are often far away from the best-fit parameter values; this is especially true in the baseline model, where the best-fit value for $\log M_\textup{1,ELG}$ is 11.78 but the posterior mean is $15.5^{+0.4}_{-0.3}$. The exact reason for the displacement may have to do with $\alpha_\textup{ELG}$, whose best-fit value is equal to the prior limit of 0 in the baseline model (as previously noted by \citealt{rocher2024desionepercentsurveyexploring}). The best-fit value corresponds to a very low-volume region of parameter space in our HOD parameterisation, as even a slight absolute increase in $\alpha_\textup{ELG}$ substantially changes the number of satellite ELGs when $\log M_\textup{1,ELG}$ is small. The marginalised posterior may therefore be pulled away from the best-fitting point to other regions with lower likelihood but higher prior volume.

The $\alpha_\textup{ELG}$ marginalised posteriors are also noteworthy for, in models with conformity, having a non-uniform prior. In particular, this prior was set to $\mathcal{N}(1.0, 0.2)$ in these models. However, the model with ELG conformity but without secondary bias still prefers lower values of $\alpha_\textup{ELG}$, with a posterior mean around 0.7. It is only when secondary bias is introduced that the preference of the posterior for lower values is eased (though the best-fit value is still very low at 0.29).

The value of $\gamma_\textup{ELG}$ tends to be unconstrained. The reason for this is that a change in a high value of $\gamma_\textup{ELG}$ does not substantially change the ELG central HOD: when $\gamma_\textup{ELG} M$ is much greater than 1, the $\Phi$ term in equation \ref{eq:n_cen_elg} is roughly constant in $\gamma_\textup{ELG}$. This may be alleviated in future investigations by using a different parameterisation, a more restrictive prior, or even by setting $\gamma_\textup{ELG}$ to infinity if a reduction of the parameter space dimensionality is preferred.

\begin{figure}
    \centering
    \includegraphics[width=\linewidth]{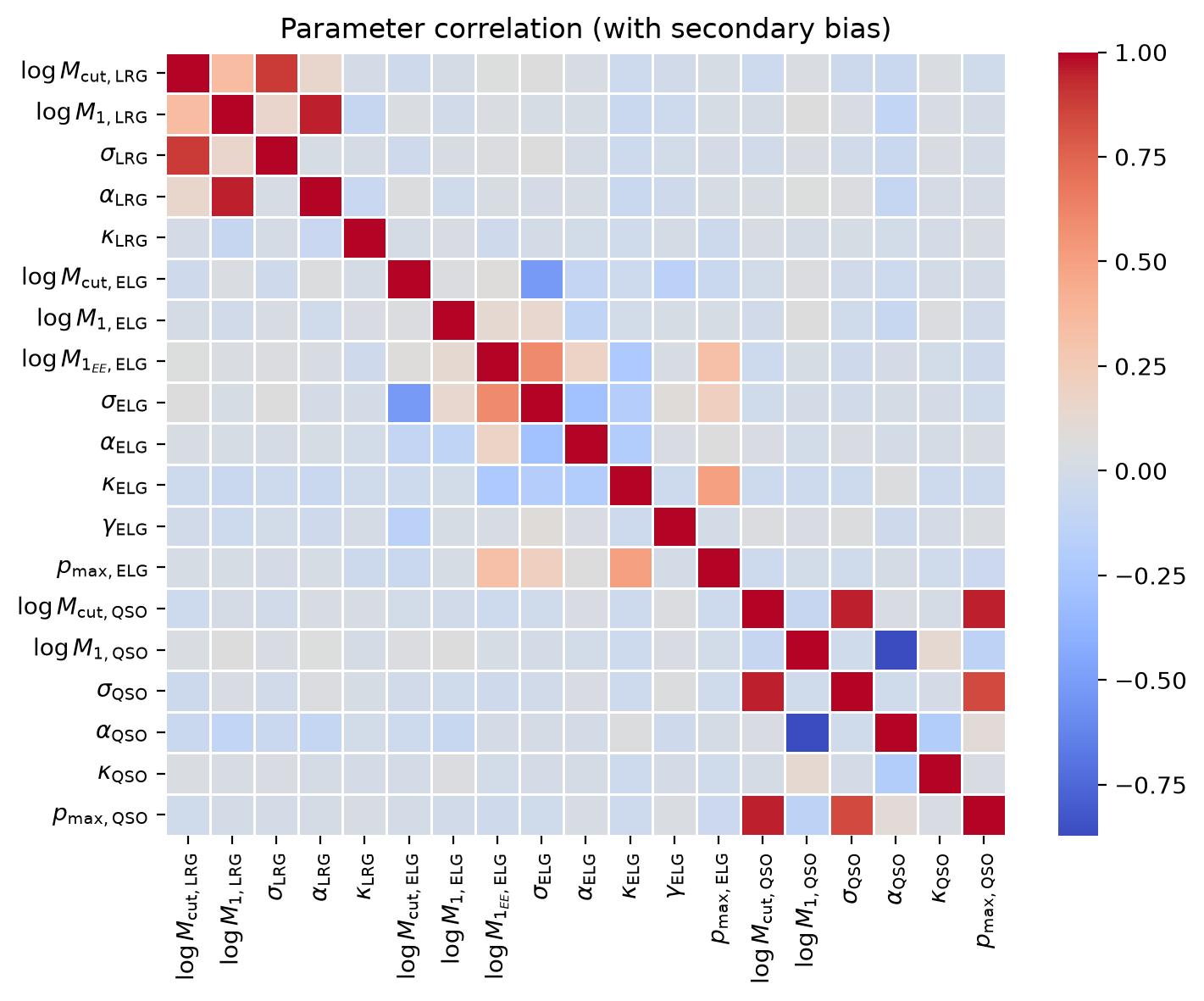}
    \caption{Heatmap of the correlation between the different HOD parameters when fitting to observational data in the secondary bias model (which incorporates all auto- and cross-correlations of all three tracers, ELG conformity, and secondary bias). The secondary bias parameters themselves are not included, as they are not sampled in the chains.}
    \label{fig:correlation_heatmap}
\end{figure}

The heatmap in Figure \ref{fig:correlation_heatmap} showcases the correlation between the HOD parameters when fitting to all three tracers. From this plot, we can see that individual parameters are only weakly correlated or anticorrelated with parameters of different tracers, highlighting that the effects of including cross-correlation in the fitting tend to be indirect and do not result in a strong correlation between specific pairs of parameters across tracers. Within tracers, specific tracer pairs are more closely connected; for example, $\log M_\textup{1,LRG}$ is highly correlated with $\alpha_\textup{LRG}$, and $\log M_\textup{1,QSO}$ is highly \textit{anti}correlated with $\alpha_\textup{QSO}$. Typically, these are due to a specific degeneracy between two parameters in describing the shape of a HOD function. For example, $\log M_\textup{cut,LRG}$ and $\sigma_\textup{LRG}$ both affect the number of central LRGs in lower-mass halos, so effects which prefer higher values in one will also prefer higher values in the other. However, in the case of ELGs, the results are not so clear-cut. Rather than displaying high (anti)correlation in specific parameter pairs and low correlation in others, there exists medium (anti)correlation across many pairs of ELG parameters. This points towards degeneracies between the ELG HOD parameters as described by our model. It is possible that alternate parameterisations of the ELG HODs may reduce these degeneracies, possibly allowing the ELG HOD to be described using fewer, more-well-fit parameters.

\subsubsection{Performance}
All performance-testing runs were completed on the COSMA8 supercomputer. In particular, they were tested on dual 64-core Rome 7H12 processors with a 2.6GHz clock speed and 1 TB RAM.

In the baseline model, 50,000 steps were computed in 296 seconds, for an average of 168 steps per second. Due to the higher number of paircounting tables involved in computing correlation functions with ELG conformity than in the baseline model, doing so has a higher cost; 50,000 steps were computed in 444 seconds in the conformity model, for an average of 113 steps per second.

It should be noted that each calculation of the correlation function scales with the size of the $W$ arrays, i.e. the number of bins in halo mass, $r_p$, and $\pi$. However, it does not scale with the size of the simulation; this means that an ideal use case for this method from a performance perspective is simulations with a very large box size. Moreover, simulations with a larger box size typically have poorer resolution. This also makes the HOD method more attractive in these instances than alternative means of creating mocks, such as subhalo abundance matching \citep{sham}, for which resolution is more of a limiting factor. Higher-volume simulations do mean that the paircounting step in the halo tabulation method takes longer; however, this is a one-time cost which does not impact the parameter space sampling procedure.

We have not investigated parallelisations of the correlation function calculations. This is because the independence of the walkers in MCMC chains, as well as the partial independence of the walkers in CMA-ES optimisation, make them more natural candidates for parallelism. The paircounting procedure, on the other hand, may be parallelised using existing packages such as \texttt{Corrfunc} \citep{Sinha_2019}.
\section{Conclusions}\label{section:conclusions}
For multi-tracer galaxy surveys such as DESI, it is valuable to create mock galaxy catalogues with multiple tracers. Such mock galaxy catalogues allow us to improve our statistical analysis of galaxy clustering, and to test potential systematic effects in our analysis pipelines.

Incorporating multiple tracers into a mock galaxy catalogue substantially increases the complexity of the catalogue's creation. This is true when using the HOD method to assign galaxies to a simulation: each tracer must use a different HOD function with its own set of parameters. This higher number of parameters makes it computationally more difficult to fit said parameters to observational data. Moreover, the fitting procedure itself becomes more complicated, as it is ideal for the mock to be able to reproduce not only the autocorrelation of the clustering of each tracer, but also the cross-correlation between different tracers.

The halo tabulation method lets one efficiently calculate the correlation function of a mock galaxy catalogue produced via the HOD method. This allows a high-dimensional parameter space to be traversed by an MCMC chain in a reasonable amount of time, which is valuable when attempting to fit HOD parameters to observational data. We have demonstrated how to calculate the cross-correlation between two different tracers via the halo tabulation method, as well as how to incorporate ELG conformity, an extension to the baseline HOD method in which ELG satellite galaxies are more likely to be found around ELG central galaxies. Finally, we have demonstrated how to perform this in the presence of secondary biases, properties other than mass which impact the expected number of galaxies in a halo.

Using the above techniques, we produce mocks which contain LRGs, ELGs, and QSOs, and whose auto- and cross-correlations thereof have been fit to observational clustering data from DESI DR1. When omitting ELGs from the model, it is relatively easy to find HOD parameters which give a satisfactory goodness-of-fit to the clustering data of LRGs and QSOs, with a $\chi^2/\textup{D.O.F.}$ of 1.1; however, the goodness-of-fit drops significantly when attempting to fit ELGs and their clustering as well, bringing the $\chi^2/\textup{D.O.F.}$ up to 2.7. The goodness-of-fit is improved substantially (to a $\chi^2/\textup{D.O.F.}$ of 2.3) by incorporating ELG conformity into the model, and slightly improved further ($\chi^2/\textup{D.O.F.} = 2.2$) when we also introduce halo environmental overdensity as a secondary bias parameter for ELGs. However, neither of these extensions to the model are enough to make the goodness-of-fit truly satisfactory. It remains to be seen how to use the HOD method to create mock galaxy catalogues for LRGs, ELGs, and QSOs simultaneously whose clustering can be well-fit to current observational data.

\section{Data availability}
The mock catalogues discussed in this article will be shared on reasonable request to the corresponding author. The source code used to generate the catalogues is publicly available as a fork of the \texttt{abacusutils} package at \url{https://github.com/rtg142857/abacusutils}.

\section{Acknowledgments}
We are grateful to John Helly, Alex Smith, Shaun Cole, Ashley Ross, Boryana Hadzhiyska, and Lehman Garrison, for their assistance in manifold parts of the research process. We are also grateful to the authors of the AbacusHOD code \citep{Yuan2021_AbacusHOD}, which formed the backbone for much of the code used in this paper.

AM is supported by the Durham Prize Scholarship in Astroparticle Physics. WE acknowledges support from the Royal Astronomical Society and STFC Consolidated Grant ST/X001075/1.

This material is based upon work supported by the U.S. Department of Energy (DOE), Office of Science, Office of High-Energy Physics, under Contract No. DE--AC02--05CH11231, and by the National Energy Research Scientific Computing Center, a DOE Office of Science User Facility under the same contract. Additional support for DESI was provided by the U.S. National Science Foundation (NSF), Division of Astronomical Sciences under Contract No. AST-0950945 to the NSF's National Optical-Infrared Astronomy Research Laboratory; the Science and Technology Facilities Council of the United Kingdom; the Gordon and Betty Moore Foundation; the Heising-Simons Foundation; the French Alternative Energies and Atomic Energy Commission (CEA); the Secretariat of Science, Humanities, Technology and Innovation (SECIHTI) of Mexico; the Ministry of Science, Innovation and Universities of Spain (MICIU/AEI/10.13039/501100011033), and by the DESI Member Institutions: \url{https://www.desi.lbl.gov/collaborating-institutions}. Any opinions, findings, and conclusions or recommendations expressed in this material are those of the author(s) and do not necessarily reflect the views of the U. S. National Science Foundation, the U. S. Department of Energy, or any of the listed funding agencies.

The authors are honored to be permitted to conduct scientific research on I'oligam Du'ag (Kitt Peak), a mountain with particular significance to the Tohono O'odham Nation.

This work used the DiRAC@Durham facility managed by the Institute for Computational Cosmology on behalf of the STFC DiRAC HPC Facility (\url{www.dirac.ac.uk}). The equipment was funded by BEIS capital funding via STFC capital grants ST/K00042X/1, ST/P002293/1, ST/R002371/1 and ST/S002502/1, Durham University and STFC operations grant ST/R000832/1. DiRAC is part of the National e-Infrastructure.
\bibliographystyle{mnras}
\bibliography{references} 
\label{lastpage}
\end{document}